%% file: main.tex
\documentclass[letterpaper,twocolumn,10pt]{article}
\usepackage{usenix-2020-09}

\usepackage{amsmath,amssymb,amsthm}
\usepackage{graphicx}
\usepackage{booktabs}
\usepackage{array}
\usepackage{multirow}
\usepackage{float}
\usepackage{placeins}
\usepackage{balance}
\hypersetup{hypertexnames=false}

\newtheorem{theorem}{Theorem}

\newtheorem{corollary}{Corollary}
\newtheorem{proposition}{Proposition}
\newtheorem{remark}{Remark}
\newtheorem{definition}{Definition}

\newcommand{\bbE}{\mathbb{E}}

\newcommand{\bbR}{\mathbb{R}}
\newcommand{\calB}{\mathcal{B}}
\newcommand{\calN}{\mathcal{N}}
\newcommand{\eps}{\varepsilon}

\usepackage{xcolor}

\newif\ifusenixsubmission
\usenixsubmissiontrue

\title{\textsc{Chirp}: Action-Stream Watermarking for Vision-Language-Action Policy Provenance}
\input{authors}
\hypersetup{pdftitle={CHIRP: Action-Stream Watermarking for Vision-Language-Action Policy Provenance}}
\author{{\normalfont\begin{tabular}{@{}c@{}}\ChirpAuthors\end{tabular}}}
\date{}

\begin{document}

\maketitle
\begin{abstract}
\input{sections/00_abstract}
\end{abstract}

\section{Introduction}\label{sec:intro}
\input{sections/01_introduction}

\section{Background and Threat Model}
\input{sections/02_background}

\section{Method: Chirp Watermark}
\input{sections/03_method}

\section{Theoretical Analysis}
\input{sections/04_theory_3}

\section{Experiments}
\input{sections/experiments_plus}

\section{Discussion and Limitations}
\input{sections/06_discussion_usenix}

\section{Conclusion}
\input{sections/07_conclusion_usenix}

\section*{Ethical Considerations}
\input{sections/16_ethics}

\section*{Open Science}
\input{sections/15_open_science}

\FloatBarrier

\bibliographystyle{plain}
\bibliography{references}

\appendix
\input{sections/08_appendix}

\balance

\end{document}

%% file: authors.tex
\hypersetup{pdfauthor={Yudong Gao, Qingyue Wang, Yuanyuan Yuan, Zongjie Li, Linghan Chen, Zimo Ji, Wei Meng, Shuai Wang}}
\newcommand{\ChirpAuthors}{%
  Yudong Gao\textsuperscript{1}\qquad
  Qingyue Wang\textsuperscript{1}\qquad
  Yuanyuan Yuan\textsuperscript{2}\qquad
  Zongjie Li\textsuperscript{1}\\[2pt]
  Linghan Chen\textsuperscript{3}\qquad
  Zimo Ji\textsuperscript{1}\qquad
  Wei Meng\textsuperscript{4}\qquad
  Shuai Wang\textsuperscript{1}\\[5pt]
  \textsuperscript{1}The Hong Kong University of Science and Technology
  \quad\textsuperscript{2}Tsinghua University\\[1pt]
  \textsuperscript{3}Adelaide University
  \quad\textsuperscript{4}The Chinese University of Hong Kong\\[3pt]
  {\normalsize\href{mailto:ygaodj@connect.ust.hk}{\texttt{ygaodj@connect.ust.hk}}}%
}

%% file: sections/00_abstract.tex
When a robot execution is disputed, an auditor may need to determine which endpoint or device issued its commands. Existing robot watermarks often require access to policy weights or a particular stochastic sampler. We present \textsc{Chirp}, an action-stream watermark for deterministic and stochastic vision-language-action (VLA) policies. A trusted endpoint or device adds a low-amplitude chirp after action decoding. Closed-loop calibration identifies a frequency band in which embedding preserves task performance but sustained attenuation impairs control. A deployment key and a fresh episode nonce determine the chirp for each execution. An auditor can verify the claimed source from action logs, recorded end-effector motion, or fixed-view video.
We evaluate \textsc{Chirp} on seven policies spanning five action-generation families, with hardware tests on two physical robots. On each arm, the registered key ranked first among 201 candidates on the marked log. In our OpenVLA experiments, the tested causal removal settings that suppressed verification retained at most $4\%$ task success.

%% file: sections/01_introduction.tex
Vision-Language-Action (VLA) policies encode valuable robotic skills by mapping visual observations and language instructions to actions through diverse action-generation families, including discrete token decoding, continuous regression, flow matching, diffusion, and world-model control~\cite{kim2024openvla,kim2025oft,zhao2023aloha,chi2023diffusion,black2024pi0}.
Cross-embodiment training allows one policy to control different robots, while cloud APIs, licensed systems, and embedded firmware enable the same policy to be deployed across heterogeneous platforms~\cite{openx2024,octo2024}. When several endpoints or robots run the same policy, identifying the policy alone does not tell an auditor which deployment issued a disputed sequence of actions.

Regulatory frameworks for high-risk AI and automated driving already require execution-related event logging in specified settings, making recorded executions an increasingly relevant object for provenance verification~\cite{euaiact2024,unece2021alks}.
To identify the issuing endpoint or device, an execution record must carry evidence specific to that deployment.
Watermarking provides a mechanism for establishing this binding by embedding identifiable evidence into the behavior produced by the policy, while preserving normal task execution~\cite{sun2026guardvla,liu2026watermark}.

Existing robot watermarking methods realize such provenance through signals tied to particular policy internals or action-generation mechanisms.
CoNoCo~\cite{conoco2025} modifies the exploration noise of stochastic policies, while latent watermarking~\cite{liu2026watermark} marks the latent seed used by flow- or diffusion-based action generators.
Temporal~\cite{chen2021temporal} and backdoor-based~\cite{sun2026guardvla} watermarks require retraining or direct access to policy weights.
Nevertheless, these dependencies restrict their applicability across VLAs' action-generation families and deployments: deterministic policies provide no stochastic noise to modify, while distributed third-party policies may not permit retraining or access to their internal weights and parameters.

\begin{figure}[tbp]
\centering
\includegraphics[width=0.9\columnwidth]{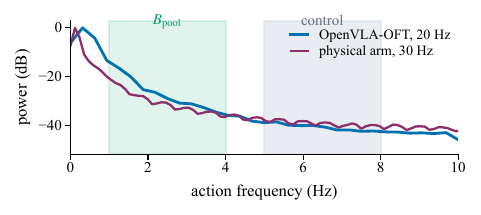}
\caption{Clean action spectra on a simulated and physical robot. Both concentrate energy in the low-frequency candidate range; closed-loop intervention determines task relevance.}
\label{fig:insight}
\end{figure}

\noindent \textbf{Our Insight: Action Stream as a Carrier.}
Despite the differences in action generation, every VLA ultimately emits decoded actions through a control interface before they are executed by the robot. This post-decoder action stream provides a common carrier for deployment provenance, as watermarking can operate on the generated actions without depending on how the policy internally produces them. Moreover, since these actions directly drive the robot, the embedded provenance evidence can propagate from the action stream into the resulting physical behavior, allowing verification even when policy internals are unavailable.

\noindent \textbf{Challenges.}
However, moving the watermark to the action stream also exposes it to direct manipulation after action generation, which introduces two challenges for reliable provenance verification. First, an adversary may estimate and modify the embedded signal while preserving normal task execution, reducing its \textit{detectability} and causing a genuine execution to evade verification. We therefore measure both the probability of detecting the watermark after removal and the cost of removal to task performance. Second, a fixed or reusable watermark also limits \textit{specificity}, as an adversary may copy valid watermark evidence from one authorized execution to another action stream~\cite{kutter2000copy}, causing false attribution to the original deployment. Preventing such forgery requires the watermark to vary across executions, so that evidence valid for one execution does not authenticate another.

\noindent \textbf{Solution.}
These challenges motivate \textsc{Chirp}, an architecture-independent watermark for deterministic and stochastic VLA policies that uses the post-decoder action stream as its carrier, without retraining or access to policy weights or samplers.

To preserve detectability under manipulation, \textsc{Chirp} couples the watermark with task-relevant control. We find that substantial control energy is concentrated in low-frequency ranges (Figure~\ref{fig:insight}) due to robot inertia and limited actuator bandwidth. Thus, \textsc{Chirp} uses one-time closed-loop calibration to identify a task-coupled band in which low-amplitude embedding preserves task performance while attenuation disrupts task-relevant control. We test whether the same band remains task-relevant as the policy, task, or load changes.

To maintain specificity, \textsc{Chirp} derives the watermark from a secret deployment key and a fresh episode nonce, which determine an execution-specific sweep interval, phase, and action-space direction within the calibrated band. The resulting chirp is therefore specific to both the deployment and execution, so that watermark evidence from one execution is not valid for another.
\textsc{Chirp} then embeds the chirp into generated actions, and the owner later reconstructs the expected pattern from the key and nonce for verification from an action log, recorded end-effector motion, or fixed-view video.

We evaluate \textsc{Chirp} on seven policy instances spanning five action-generation families, including 14-DoF bimanual control and legged locomotion. On $\pi_{0.5}$/LIBERO-10, task success changed from $85\%$ to $86\%$ with marking (paired difference $+1$ percentage point, 95\% CI $[-7,+9]$). On each of two physical arms, the registered key ranked first among 201 candidates on the marked log. In a separate replay test, the verifier rejected all 80 watermarks copied from earlier executions under a fresh nonce. In the OpenVLA sweep, causal removal settings that suppressed verification retained at most $4\%$ task success.

This paper makes the following contributions:

\begin{itemize}

    \item Conceptually, we identify the post-decoder action stream as a carrier for attributing VLA executions to registered endpoints and devices. This enables architecture-independent watermarking without retraining, policy-weight access, or decoder stochasticity, while allowing provenance evidence to propagate into observable robot behavior.

    \item Technically, we develop \textsc{Chirp}, which uses closed-loop calibration to select a task-coupled carrier band and derives an execution-specific chirp from an owner key and fresh episode nonce. We further provide keyed verification from action logs, end-effector motion, and fixed-view video, together with theoretical analysis of detection, removal, and cross-execution specificity.

    \item Empirically, we evaluate \textsc{Chirp} on seven policies spanning five action-generation families and two physical robots. We measure task utility and attribution accuracy, test replay across executions, and quantify the task cost of different removal strategies.

\end{itemize}

%% file: sections/02_background.tex
\label{sec:background}

\subsection{Policies and Action Streams}

VLA policies generate actions through several mechanisms. Token-based policies decode discrete action tokens, regression policies predict continuous commands, and flow- or diffusion-based policies sample actions from a learned distribution~\cite{kim2024openvla,kim2025oft,zhao2023aloha,chi2023diffusion,black2024pi0}. World-model policies generate action sequences using learned dynamics~\cite{hafner2023dreamerv3}. We refer to these mechanisms as ac\-tion-gen\-er\-a\-tion families. Section~\ref{sec:exp} evaluates all families. Although the families differ in internal states and sources of randomness, each sends decoded commands to the robot controller through the final-action interface.

At control step $k$, policy $\pi$ maps observation $o_k$ to action $a_k\in\bbR^n$ at control rate $f_s$. We write $a_{0:K-1}$ for the sequence of decoded commands before marking. A deterministic policy produces a fixed action for an observation through arg-max decoding or regression, whereas a stochastic policy samples from $\pi(\cdot\mid o_k)$. \textsc{Chirp} applies the same post-decoder embedding in both cases.

\textsc{Chirp} runs as a final-action hook between policy output and controller input. This placement separates watermark embedding from action generation and requires neither policy randomness nor changes to policy weights. The verifier can test the watermark in a timestamped action log or in the motion reconstructed from robot state or fixed-view video.

\subsection{Threat Model}
\label{sec:threat}

An auditor asks whether an observed execution carries the mark of a particular registered endpoint or device. The claim concerns commands that passed through its trusted hook. A copy of the same policy weights running elsewhere need not pass through that hook.

\noindent\textbf{Deployment Preconditions.}
The owner controls the final-action hook, protects its deployment key, and can run representative tasks for band calibration. The auditor needs a record of the issued actions, end-effector motion, or visible motion from a stable camera. For an episode-specific test, the auditor also needs an authentic record of the nonce assigned to that execution.

\begin{figure}[tbp]
\centering
\includegraphics[width=\columnwidth]{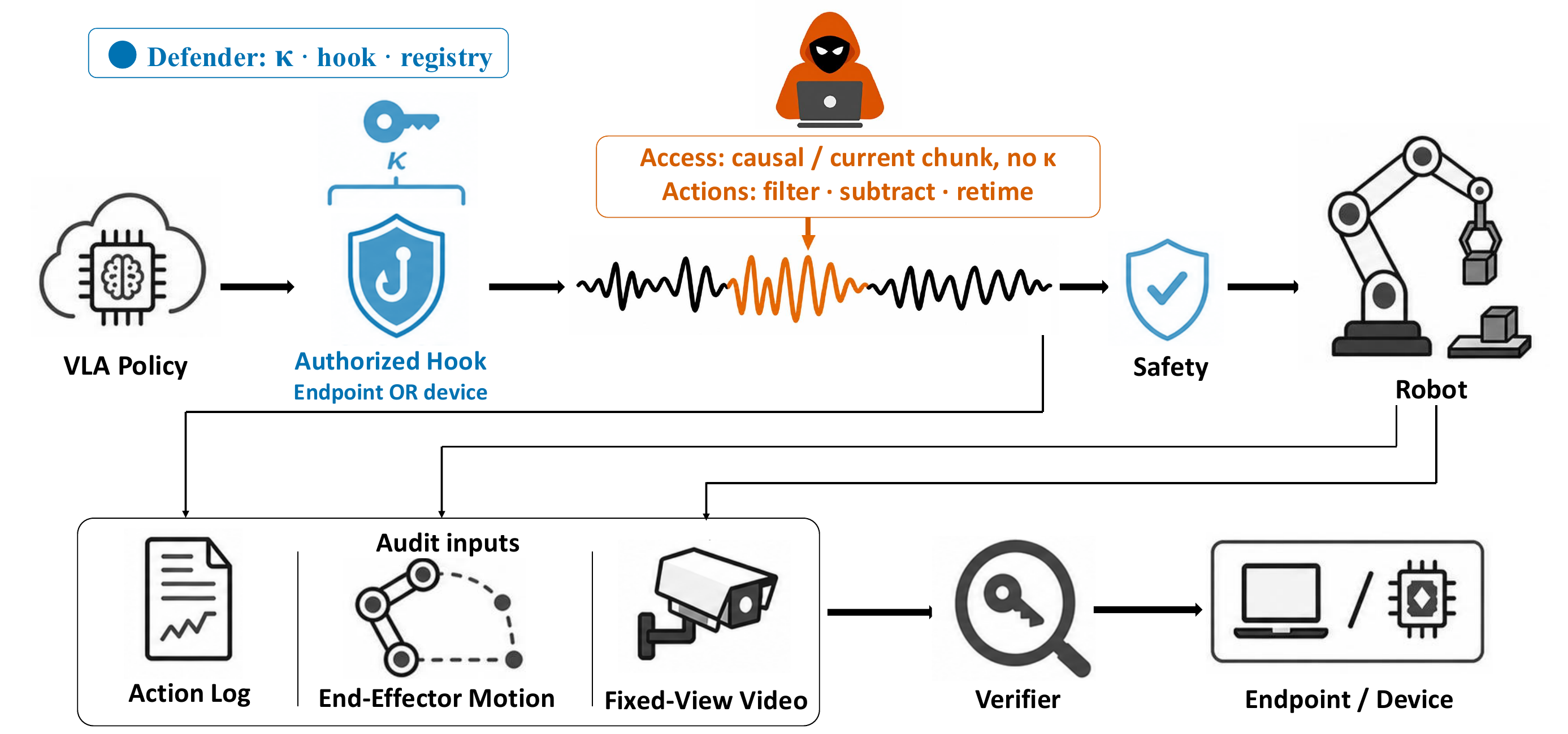}
\caption{The authorized hook marks decoded actions. A key-blind adversary can modify them before execution. The auditor tests a claimed deployment using one of three inputs.}
\label{fig:threat-model}
\end{figure}

\noindent\textbf{Integrity of Audit Inputs.}
A watermark tests the source of a signal, not when or where someone recorded it. An incident audit therefore requires independent evidence linking the recording to the event. For example, a trusted recorder could sign a digest of the log or video together with its timestamp and episode nonce at capture. If an adversary can replace or splice a public video without detection, a match alone cannot authenticate the incident. Figure~\ref{fig:threat-model} distinguishes the three observation points.

\noindent\textbf{Defender.}
In Track~1, the owner marks commands at a serving endpoint using its key $\kappa$. In Track~2, trusted firmware marks them with a device key, following prior designs that inject private excitation or check outgoing commands at a trusted controller~\cite{satchidanandan2017dynamic,hasan2023scate}. A registry links keys to endpoints or devices. The auditor uses the claimed key directly or queries a key-holding service. Searching for an unknown source requires testing multiple keys (Section~\ref{sec:attribution}).

\noindent\textbf{Adversary.}
Following Kerckhoffs's principle, the embedding and detection algorithms and all public parameters, including thresholds, timing, watermark strength, candidate pool, and episode nonce $e$, are known to the adversary. Only the deployment key $\kappa$ remains secret. We assume that the authorized hook and key remain uncompromised. The adversary may observe marked action streams, robot motion, fixed-view video, and repeated executions. After an action leaves the hook, the adversary may modify it before execution through filtering, estimation and subtraction, resampling, retiming, averaging, or learned transformations. At the causal interface, the adversary observes the current marked action and action history but no future policy output. At the stronger current-chunk interface, it observes the entire action chunk for the current policy query but no output from future queries. 

We consider two adversarial goals: removal or forgery. Removal succeeds when a modified marked action stream is rejected while its utility loss relative to the unattacked marked condition remains within the predeclared budget $\Delta_U$. Forgery succeeds when an action stream is accepted under a key the adversary does not hold, or when a watermark from an earlier execution is accepted under a fresh nonce. Theorem~\ref{thm:crypto} bounds fresh-nonce forgery by the false-attribution rate plus the adversary's pseudorandom-function advantage.

\subsection{Design Objectives}
\label{sec:objectives}

\textsc{Chirp} has five design objectives, each evaluated in Section~\ref{sec:exp}.

\noindent\textbf{O1 Effectiveness.}
The verifier should distinguish marked action streams from unmarked streams and wrong-key evaluations across ac\-tion-gen\-er\-a\-tion families, without retraining or access to policy weights or samplers.

\noindent\textbf{O2 Fidelity.}
Marking should preserve task utility relative to clean executions from matched initial states.

\noindent\textbf{O3 Behavioral Stealthiness.}
The added signal should remain small relative to natural action variation so that marked and unmarked executions are visually indistinguishable.

\noindent\textbf{O4 Practicality.}
Verification should tolerate moderate losses in action logs and motion records. Given a marked stream from a registered deployment, the auditor should rank its key first among the candidates.

\noindent\textbf{O5 Robustness.}
For each attack interface and observation budget, we ask whether the verifier can still detect the mark when task loss stays within $\Delta_U$. A copied watermark should fail verification under a fresh nonce.



%% file: sections/03_method.tex
\label{sec:method}
\begin{figure*}[t!]
\centering
\includegraphics[width=0.98\textwidth]{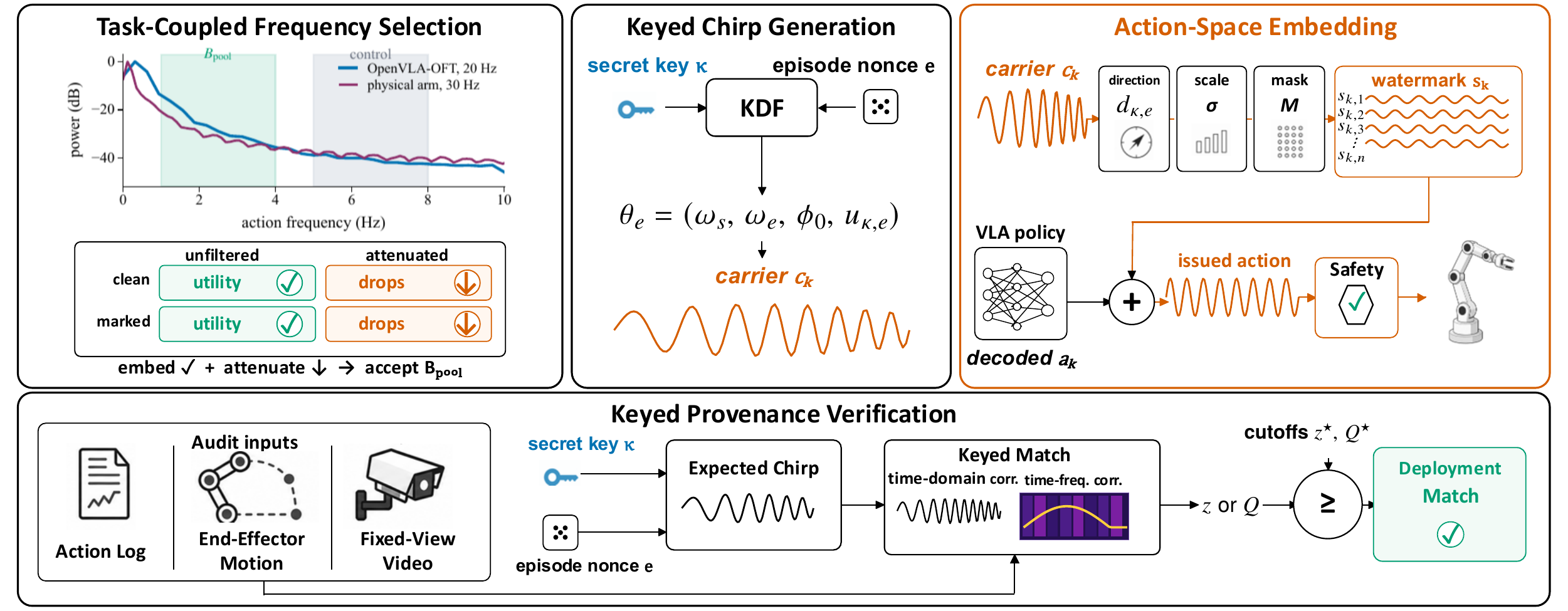}
\caption{Overview of \textsc{Chirp}. Closed-loop trials select the carrier band. The hook adds an episode-specific chirp to decoded commands. The auditor reconstructs it from the deployment key and nonce and tests the recorded actions or motion.}
\label{fig:overview}
\end{figure*}

\subsection{Design Principles and CHIRP Overview}

\textsc{Chirp} uses two properties of the control interface. First, a band that carries task-relevant commands can make sustained filtering costly. We test this property in closed loop before choosing a band. Second, the hook sees each decoded action, so it can add a signal specific to the deployment and the execution without modifying the policy or sampler.

Figure~\ref{fig:overview} shows both stages. The hook injects a chirp as it releases actions. The auditor reconstructs the expected chirp from the deployment key and nonce, then looks for its signature in an action log or motion record.

\subsection{Watermark Injection}

This subsection describes how \textsc{Chirp} constructs and injects an episode-specific watermark into the decoded action stream. It has three steps: task-coupled frequency selection, keyed chirp generation, and causal action-space embedding. 

\noindent\textbf{Task-Coupled Frequency Selection.}
\label{sec:why}
Before deployment, we specify a grid of equal-width bands and a utility-loss budget $\Delta_U$. Robot inertia and limited actuator and controller bandwidth concentrate much of the action energy at low frequencies~\cite{spong2005robot,khalil2002control}. Clean spectra (Figure~\ref{fig:insight}) guide the choice of bands to test.

For each candidate, we run unmarked and probe-marked policies from matched starts under three conditions: no filter, attenuation of the candidate band, and attenuation of a higher-frequency control band. We use the same filter design at the declared interface, with target in-band gain at most $\bar\alpha\in[0,1)$. We measure the cost of embedding on unfiltered runs. We compare each filtered condition with its own unfiltered baseline. A band qualifies if embedding costs at most $\Delta_U$, candidate-band attenuation costs more than $\Delta_U$ for both unmarked and marked runs, and control-band attenuation costs at most $\Delta_U$ for both. If several bands qualify, we select the one that maximizes the smaller of the two candidate-band losses.

With $n$ initializations, a full check costs $6n$ closed-loop executions per candidate before any reuse of controls. For example, each wrist-load check used 600 test executions (Appendix~\ref{sec:app:wrist}). Estimating verifier thresholds is a separate calibration step.

We publish the selected pool $B_{\mathrm{pool}}=[\omega_{\min},\omega_{\max}]$. A new task or controller can change which frequencies matter even when the nominal control rate stays fixed. Section~\ref{sec:discussion} describes when to recheck the pool.

\noindent\textbf{Keyed Chirp Generation.}
This step derives episode-specific watermark parameters from the deployment key $\kappa$ and a fresh nonce $e$. A fixed watermark could be copied from one action stream and replayed in a later audit. \textsc{Chirp} instead derives three parameter groups for each episode: sweep endpoints $(\omega_s,\omega_e)$ within $B_{\mathrm{pool}}$, an initial phase $\phi_0$, and an unnormalized vector $u_{\kappa,e}$ used to construct the action-space direction. To derive these parameter groups separately, \textsc{Chirp} assigns each one a public domain label $\ell\in\{\mathtt{endpoints},\mathtt{phase},\mathtt{direction}\}$ and computes
\begin{equation}
 r_{\ell}=\mathrm{SHAKE256}\!\left(
 \mathrm{HMAC\text{-}SHA\text{-}256}_{\kappa}(\ell\,\|\,e)\right),
 \label{eq:kdf}
\end{equation}
where $\|$ denotes concatenation and $r_\ell$ is the pseudorandom byte stream associated with domain $\ell$. The label is a fixed string that separates streams used for different purposes. HMAC-SHA-256 provides the keyed derivation~\cite{nist2008hmac}, while SHAKE256 expands its output into the required pseudorandom values~\cite{nist2015sha3}. Parsing the three streams defines the episode state
$\theta_e=(\omega_s,\omega_e,\phi_0,u_{\kappa,e}).$
The verifier reconstructs the expected template from $(\kappa,e)$. A fresh nonce changes the template used for comparison, and separate domain labels let the hook resample endpoints without changing the phase or direction.

A chirp spanning too narrow a frequency range can be removed by a narrow notch filter. \textsc{Chirp} therefore requires $|\omega_e-\omega_s|\geq\Delta_{\min}$ and resamples the endpoints until this condition holds. The accepted pair defines $B_e=[\min(\omega_s,\omega_e),\max(\omega_s,\omega_e)] \subseteq B_{\mathrm{pool}}$, with its order specifying the initial sweep direction. Appendix~\ref{sec:exp:minexcursion} evaluates the effect of $\Delta_{\min}$.

\textsc{Chirp} repeatedly sweeps from $\omega_s$ to $\omega_e$ and then back to $\omega_s$. Let $f_s$ denote the control rate, and let the public parameter $P$ denote the number of control steps in each one-way sweep. A one-way sweep therefore lasts $T_0=P/f_s$ seconds. At step $k$, $j_k=\lfloor k/P\rfloor$ identifies the current sweep, and $\tau_k=(k\bmod P)/f_s$ is the time elapsed since that sweep began. The start and end frequencies of sweep $j$ are $(\omega_{j,0},\omega_{j,1})=(\omega_s,\omega_e)$ when $j$ is even and $(\omega_e,\omega_s)$ when $j$ is odd. Following the standard swept-frequency construction~\cite{boashash2015time}, define the sweep rate $b_j=(\omega_{j,1}-\omega_{j,0})/T_0$ and the midpoint frequency $\bar\omega=(\omega_s+\omega_e)/2$. The phase at step $k$ is
\begin{equation}
 \phi_k=2\pi\!\left(j_kT_0\bar\omega+\omega_{j_k,0}\tau_k
          +\tfrac12 b_{j_k}\tau_k^2\right)+\phi_0 ,
 \label{eq:phase}
\end{equation}
where $\phi_0$ is the keyed initial phase in $\theta_e$. The term $j_kT_0\bar\omega$ carries forward the phase accumulated during earlier sweeps, so reversing direction does not reset the phase. Appendix~\ref{sec:app:repro} reports the evaluated control rates and chirp parameters.

The chirp above defines a scalar temporal waveform. To embed it in an
$n$-dimensional action, \textsc{Chirp} derives an episode-specific unit
direction. The direction stream generates $u_{\kappa,e}\sim\calN(0,I_n)$ and normalizes it as
$
d_{\kappa,e}
=\frac{u_{\kappa,e}}{\lVert u_{\kappa,e}\rVert}
\in\bbR^n.
$
Because the Gaussian distribution is isotropic, no action dimension is favored. The direction remains fixed throughout the episode, allowing the verifier to project every observed action onto the same direction and accumulate the watermark evidence.

\noindent\textbf{Action-Space Embedding.}
This step uses the phase sequence $\{\phi_k\}$ and episode-specific direction $d_{\kappa,e}$ derived above to embed the chirp into decoded actions. At step $k$, the scalar chirp value is $c_k:=\cos\phi_k$. To keep the perturbation small, \textsc{Chirp} scales each action dimension by its standard deviation in clean rollouts and excludes discrete dimensions. Spreading the watermark along $d_{\kappa,e}$ also allows the verifier to combine evidence coherently across the watermarked dimensions. The watermark, issued action, and executed action are
\begin{subequations}\label{eq:embed}
\begin{align}
 s^{\kappa,e}_k
   &=\eps\,c_k\,(d_{\kappa,e}\odot M)\odot\sigma,
   \label{eq:wmsignal}\\
 a_k^{\mathrm{iss}}&=a_k+s_k^{\kappa,e},\qquad
 \tilde a_k=\Pi_{\mathcal A}(a_k^{\mathrm{iss}}).
\end{align}
\end{subequations}
Here $\eps$ controls the watermark strength,
$\sigma\in\bbR^n$ contains per-dimension action standard deviations estimated
from clean rollouts, $M\in\{0,1\}^n$ excludes discrete dimensions such as a
binary gripper, and $\odot$ denotes element-wise multiplication. The
watermarking layer issues $a_k^{\mathrm{iss}}$, which the safety projection
$\Pi_{\mathcal A}$ maps to the executed action $\tilde a_k$. Because
$d_{\kappa,e}$ is normalized before applying $M$, masking contributes the
factor $\lVert d_{\kappa,e}\odot M\rVert^2$ to the correct-key mean shift.

Embedding is causal because $\theta_e$ is generated before execution and $c_k$ depends only on $\theta_e$ and the current step index. Step $k$ therefore uses only the current decoded action $a_k$ and fixed deployment parameters, without accessing future policy outputs. This allows \textsc{Chirp} to operate at interfaces that release one command at a time.

Although the chirp sweeps within $B_e\subseteq B_{\mathrm{pool}}$, a finite $K$-step window leaks some spectral energy outside $B_{\mathrm{pool}}$. Let $\beta$ denote this finite-window leakage. The fraction $1-\beta$ lies inside the task-coupled pool, whereas $\beta$ may survive broad-pool attenuation. The theoretical analysis in Section~\ref{sec:theory} uses $\beta$ to characterize the residual after filtering. Across the evaluated chirp parameters, $\beta$ averages $0.022$ at the primary verification horizon and decreases with longer horizons, leaving $97.8\%$ of the watermark energy inside the pool. Appendix~\ref{sec:app:repro} reports the evaluated horizons.

\subsection{Keyed Provenance Verification}
\label{sec:detect}

The auditor may receive one of three audit inputs: an action log, recorded end-effector motion, or fixed-view video. For each input, the auditor reconstructs the expected temporal chirp from $(\kappa,e)$ and tests whether it appears in the observation. An action log preserves both the key-derived action-space direction and the temporal chirp pattern. Recorded motion and fixed-view video carry the temporal pattern into observable motion. Each audit input supports episode-level detection and multi-episode aggregation across distinct nonces.

\noindent\textbf{Action Stream Available.}
The action-stream detector standardizes the observed actions, projects them onto the key-derived direction, and correlates the resulting sequence with the expected temporal chirp. Let $\hat a_k$ denote the action observed at the declared action interface. We first consider the issued-action interface. Under the unmarked hypothesis $H_0$, the auditor observes $\hat a_k=a_k+n_k$. Under the marked hypothesis $H_1$, it observes $\hat a_k=a_k+s_k^{\kappa,e}+n_k$, where $a_k$ is the unknown clean action and $n_k$ represents channel or observation noise. Detection treats the clean action as a nuisance component and uses clean-rollout statistics fixed before verification. The auditor standardizes the observed action as $r_k=(\hat a_k-\mu)\oslash\sigma$, where $\mu$ and $\sigma$ are the per-dimension mean and standard deviation estimated from independent clean rollouts.

The auditor projects the standardized action onto the key-derived direction: $\rho_k=\langle r_k\odot M,d_{\kappa,e}\odot M\rangle$. Under $H_1$, the watermark contributes $\eps\lVert d_{\kappa,e}\odot M\rVert^2\cos\phi_k$ to this projection. Multiplying by the expected temporal pattern makes the watermark-induced term proportional to $\cos^2\phi_k$, so its contributions add across the episode. We therefore define
\begin{equation}
 p_k=\rho_k\cos\phi_k
 \label{eq:proj}
\end{equation}
and compute the studentized score
\begin{equation}
 z=\frac{\sqrt K\,\bar p}{\hat\sigma_p},
 \qquad
 \bar p=\frac{1}{K}\sum_{k=0}^{K-1}p_k ,
 \label{eq:z}
\end{equation}
where $\hat\sigma_p$ is the sample standard deviation of $\{p_k\}_{k=0}^{K-1}$. The correlation is the Neyman--Pearson statistic for a known signal in spherical Gaussian noise~\cite{kay1993fundamentals,vantrees2004detection}. We use its studentized, empirically calibrated form for general action processes.

The episode-level action-stream detector is
$\mathsf{Detect}^{\mathrm{act}}_\kappa(\hat a,e)
=\mathbf{1}[z(\hat a;\kappa,e)\geq z^\star]$.
We calibrate $z^\star$ on independent same-protocol null data for a target false-attribution rate $\alpha_0$. The primary verifier uses $K\geq P$ action steps and therefore observes at least one complete sweep. For $K<P$, it matches the corresponding partial chirp and calibrates $z^\star$ on null streams of the same length.

At the declared action interface, the auditor may observe the executed action $\tilde a_k$ after safety projection. Its marked increment is $ \Delta_{\Pi,k}=\Pi_{\mathcal A}(a_k+s_k^{\kappa,e})-\Pi_{\mathcal A}(a_k)=s_k^{\kappa,e}+\chi_k\odot\sigma , $ where $\chi_k$ is the normalized projection residual. The theoretical analysis in Section~\ref{sec:theory} characterizes how this residual affects the correct-key mean shift and the number of action steps required for detection.

The detector also handles common gain and timing uncertainty between execution and audit. Studentization makes the score invariant to a positive common gain applied to the projection products. For timing uncertainty, the auditor searches a finite, predeclared set $\Lambda$ of delays, sampling-rate changes, and parametric time warps using $z_{\mathrm{align}}=\max_{\lambda\in\Lambda} z(T_\lambda\hat a;\kappa,e)$, where $T_\lambda$ applies the transformation $\lambda$. The same search is included in null calibration, so the threshold accounts for the number of tested transformations.

Some experiments use a 32-decoy score: on the same stream and nonce, we subtract the mean correlation for 32 fixed wrong keys from the claimed key's correlation and divide by their sample standard deviation. For $m$ streams with distinct nonces, the auditor aggregates episode scores computed by the chosen rule. Let $z_i$ denote the resulting score for episode $i$, including any predeclared alignment search. The multi-episode detector uses
\begin{equation}
 (C_m,A_m)=
 \left(
 \left|\sum_{i=1}^{m}z_i\right|,
 \sum_{i=1}^{m}|z_i|
 \right).
 \label{eq:absverify}
\end{equation}
The grouped detector $\mathsf{Detect}^{\mathrm{grp}}_{\kappa}$ accepts when $C_m\ge c_m^\star$ or $A_m\ge a_m^\star$. The statistic $C_m$ detects watermark contributions with a consistent sign, whereas $A_m$ remains sensitive when their signs vary across episodes. We calibrate $(c_m^\star,a_m^\star)$ using held-out same-protocol null groups processed by the same detection pipeline. We allocate the target false-positive rate between the two branches by Bonferroni correction. This allocation applies to one claimed key, not an entire registry.

\noindent\textbf{Motion or Video Available.}
For recorded motion or video, the auditor extracts $J$ observable motion channels $y_{k,j}$, such as recorded end-effector coordinates or fixed-view optical-flow summaries. Robot dynamics and the observation process can change the phase and sign of the temporal pattern. The observation detector therefore correlates each motion channel with two orthogonal components of the expected chirp, making verification independent of the action-space direction.

Let $y_j^B$ and $c^B$ denote the centered, band-limited motion channel and chirp template within $B_{\mathrm{pool}}$, and let $c^\perp$ be the Hilbert quadrature of $c^B$. Let $\hat\sigma_j$ denote the residual scale after projecting $y_j^B$ onto the two template components. For each motion channel, the detector computes
\begin{equation}
 q_j^2=
 \frac{
 \langle y_j^B,c^B\rangle^2+
 \langle y_j^B,c^\perp\rangle^2}
 {\hat\sigma_j^2\lVert c^B\rVert_2^2}.
 \label{eq:motiondet}
\end{equation}
It then combines the $J$ motion channels as $Q(\kappa,e)=\sum_{j=1}^{J}q_j^2$. The two squared correlations make $q_j^2$ invariant to phase and sign changes introduced by the robot dynamics and observation process.
Under independent standardized null components, $Q$ has mean $2J$ and variance $4J$, giving the normalized reporting statistic $z_Q=(Q-2J)/\sqrt{4J}$. For threshold selection, we calibrate $Q^\star$ directly using a held-out same-protocol null distribution, which accounts for correlations among real motion channels. The episode-level observation detector is
$
\mathsf{Detect}^{\mathrm{obs}}_\kappa(y,e)
=\mathbf{1}\!\left[Q(\kappa,e)\ge Q^\star\right].
$
Scores from multiple motion or video episodes can likewise be aggregated across distinct nonces, with the aggregate threshold calibrated on same-protocol null groups. Removal is evaluated using the audit input and detector declared before the experiment.
A key-blind removal attack succeeds only if the predeclared detector rejects
the transformed marked stream while its closed-loop task utility remains at
least $U_{\mathrm{mark}}-\Delta_U$, where $U_{\mathrm{mark}}$ is the
unattacked marked utility under matched initializations.

%% file: sections/04_theory_3.tex
\label{sec:theory}

The analysis asks why correct-key evidence separates from null inputs and whether verification survives removal, lossy observation, and replay. Appendix~\ref{sec:app:proofs} gives the formal statements and proofs. Section~\ref{sec:attribution} then presents endpoint, device, and multi-bit attribution extensions.

\subsection{Verification Effectiveness}

We first analyze the null distribution and then the accumulation of correct-key evidence.
Verification requires stable null scores and accumulating correct-key evidence. For an unmarked stream or wrong-key trial, let $\bar p=K^{-1}\sum_k p_k$. Under stationarity, zero mean, $\alpha$-mixing, and finite long-run variance, Theorem~\ref{thm:c1} shows that the long-run-variance-standardized form of $\sqrt K\,\bar p$ converges to $\calN(0,1)$ and therefore remains $O_p(1)$. Because the implemented score $z$ estimates variance within each stream, we calibrate $z^\star$ on held-out same-protocol null streams at false-attribution rate $\alpha_0$.

With the correct key, the watermark adds $\eps\lVert d_{\kappa,e}\odot M\rVert^2\cos^2\phi_k$ coherently to each $p_k$. Let $n$ be the action dimension, $q=\lVert M\rVert^2$ the number of marked dimensions, $\eta_{c,K}=K^{-1}\sum_k\cos^2\phi_k$ the average chirp power, and $L_{\Pi,K}$ the projection loss. Averaging over the isotropic keyed direction, Theorem~\ref{thm:c2} gives
\begin{equation}
 \bbE_\kappa[\bar p]
 \geq
 \frac{\eps q}{n}\bbE_\kappa[\eta_{c,K}]
 -
 \bbE_\kappa[L_{\Pi,K}]
 =:\delta_{\Pi,K}.
 \label{eq:theory-power-summary}
\end{equation}
For a fixed key and nonce, if the post-projection shift is bounded below by a positive constant and the centered projection products have finite positive long-run variance, the correct-key noncentrality grows as $\Omega(\sqrt K)$.

This coherent accumulation determines the required observation length. For a post-projection shift lower bound $\delta>0$ and long-run standard deviation $\sigma_\infty$, Theorem~\ref{thm:c4} gives the asymptotic observation-length rule for false-attribution and miss rates $\alpha_0$ and $\beta_d$:
\begin{equation}
 K^\star =
 \left[
 \frac{\bigl(\Phi^{-1}(1-\alpha_0)+\Phi^{-1}(1-\beta_d)\bigr)
 \sigma_\infty}{\delta}
 \right]^2 ,
 \label{eq:theory-sample-summary}
\end{equation}
where $\Phi^{-1}$ is the standard normal quantile. Here $\delta$ lower-bounds the fixed-key shift, whereas $\delta_{\Pi,K}$ is its key-averaged counterpart. Doubling the effective signal therefore reduces $K^\star$ fourfold, while doubling the noise increases it fourfold.
Together, Theorems~\ref{thm:c1},~\ref{thm:c2}, and~\ref{thm:c4} explain why correct-key evidence separates from calibrated nulls as observations accumulate.

\subsection{Robustness and Replay Resistance}

We next examine how removal, lossy observation, and replay affect that evidence.
Consider a fixed linear time-invariant filter $H$ that attenuates the entire candidate pool. Over $K$ steps, let $a=\{(a_k-\mu)\oslash\sigma\}_{k=0}^{K-1}$ and $w=\{s_k^{\kappa,e}\oslash\sigma\}_{k=0}^{K-1}$ be zero-extended standardized sequences. Let $\beta$ be the watermark-energy fraction outside the pool, and assume $H$ has gain at most $\bar\alpha<1$ inside the pool and at most one outside it. Theorem~\ref{thm:c3} bounds the residual matched-filter response:
$
 \frac{|\langle H w,w\rangle|}{\lVert w\rVert^2}
 \leq
 \bar\alpha(1-\beta)+\beta.
 \label{eq:theory-filter-summary}
$
Stronger attenuation therefore drives this upper bound toward the finite-window leakage $\beta$.

Reducing this response, however, also removes clean control content. Let $E_{\mathrm{pool}}$ be the energy of $a$ inside $B_{\mathrm{pool}}$. Proposition~\ref{prop:removal} gives
\begin{equation}
 \lVert H(a+w)-a\rVert
 \geq
 (1-\bar\alpha)\sqrt{E_{\mathrm{pool}}}
 -
 \sqrt{\bar\alpha^2(1-\beta)+\beta}\,\lVert w\rVert.
 \label{eq:theory-removal-summary}
\end{equation}
Equation~\eqref{eq:theory-removal-summary} lower-bounds the $\ell_2$ distance between the filtered marked sequence and the clean sequence in standardized action space. The first term gives a lower bound on how much filtering changes the clean commands. From this we subtract an upper bound on the norm of the residual watermark. We measure task cost separately in closed loop.

Removal may also leave residuals with different signs across episodes. For multi-episode verification, let $\mu_i=\bbE[z_i]$ be the mean residual score in episode $i$. Proposition~\ref{prop:grouped} gives coherent-branch noncentrality $|\sum_i\mu_i|/(\sigma_z\sqrt m)$, where $\sigma_z$ is the null standard deviation of $z_i$. In contrast, $\bbE[A_m]$ increases with each $|\mu_i|$ and retains evidence when opposite signs cancel in $C_m$. Both thresholds are jointly calibrated on held-out null groups for each $m$.

We next consider lossy observation. If a channel attenuates the watermark shift by $\gamma\in(0,1]$ under a fixed key-independent noise floor, Theorem~\ref{thm:c5} gives
$
 K^\star(\gamma)
 =
 \frac{K^\star(1)}{\gamma^2},
 \label{eq:theory-lossy-summary}
$
where $K^\star(1)$ is the unattenuated length. Halving the shift requires four times as many steps, whereas a positive common gain applied to all projection products cancels from $z$ (Theorem~\ref{thm:c5prime}). Section~\ref{sec:detect} handles timing changes, and Section~\ref{sec:exp:theoryalignment-main} evaluates both relations.

Finally, we consider replay. Let $F_\kappa$ derive the watermark from key $\kappa$ and a fresh nonce $e$ whose one-time use is enforced. For an adversary $\mathcal B$ with neither $\kappa$ nor the marked response for $e$, Theorem~\ref{thm:crypto} bounds acceptance within the declared null family:
\begin{equation}
 \Pr[\mathsf{Detect}_\kappa(\mathcal B(e),e)=1]
 \leq
 \alpha_0+\epsilon_{\mathrm{PRF}},
 \label{eq:theory-fresh-summary}
\end{equation}
where $\epsilon_{\mathrm{PRF}}=\mathrm{Adv}^{\mathrm{prf}}_F(\mathcal D^{\mathcal B})$ is the corresponding PRF distinguishing advantage under the attacker's resource bound. For a secure pseudorandom function, a watermark copied under an earlier nonce is therefore accepted under a fresh challenge only near $\alpha_0$ within this null family. Section~\ref{sec:exp:freshchallenge} evaluates this setting.

\subsection{Attribution and Multi-Bit Extensions}
\label{sec:attribution}

The key identifies the endpoint or device where the hook runs. Firmware can use a persistent device tag or an auditor-issued nonce for replay-aware verification. Independent keys and disjoint bands let both layers mark the same stream.

The auditor tests one key to verify a claimed deployment. If a marked record comes from one of several registered deployments, the auditor ranks their keys by score. When the source may lie outside the registry, the auditor also needs a threshold on the maximum score to decide whether to accept the winner. We evaluate this decision on video in Table~\ref{tab:registry-video}.

For direct identifier recovery, \textsc{Chirp} can also encode a $B$-bit deployment identifier $\mathsf{id}\in\{0,1\}^B$. The owner derives $B$ domain-separated keyed chirps, encodes each bit $\mathsf{id}_b$ in the sign of one chirp, and superposes them at strength $\eps/\sqrt B$ per chirp to keep the total watermark power fixed. The auditor recovers the bit signs using $B$ matched filters, enabling direct identifier decoding without a registry-wide key search. Table~\ref{tab:capacity} reports the decoding results, and Appendix~\ref{sec:app:extended-method} gives the complete construction and capacity analysis.

%% file: sections/experiments_plus.tex
\label{sec:exp}

We organize the evaluation around four research questions.

\begin{description}

\item[RQ1] \emph{Effectiveness.}
Can an auditor verify a claimed deployment across action-generation families, and how does \textsc{Chirp} compare with other watermarks?

\item[RQ2] \emph{Fidelity and Behavioral Stealthiness.}
Does embedding preserve task utility while keeping the watermark small relative to natural action variation?

\item[RQ3] \emph{Practicality.}
Which records support verification, and can an auditor identify the source of a marked stream among registered deployments?

\item[RQ4] \emph{Robustness.}
Can key-blind or verifier-aware removers prevent correct-key verification without exceeding the predeclared task-utility tolerance?

\end{description}

\begin{table}[tbp]
\centering
\caption{Target policies and evaluation settings across different ac\-tion-gen\-er\-a\-tion mechanisms.}
\label{tab:target_policies}
\small
\begin{tabular*}{\columnwidth}{@{\extracolsep{\fill}}lll@{}}
\toprule
\textbf{Policy} & \textbf{Generation} & \textbf{Task / Platform} \\
\midrule
OpenVLA-7B~\cite{kim2024openvla} & Token & LIBERO \\
OpenVLA-OFT~\cite{kim2025oft} & Regression & LIBERO \\
ACT~\cite{zhao2023aloha} & Regression & ALOHA \\
$\pi_0$~\cite{black2024pi0} & Flow & LIBERO \\
$\pi_{0.5}$~\cite{pi05} & Flow & LIBERO \\
DreamerV3~\cite{hafner2023dreamerv3} & World Model & Walker Walk \\
RynnVLA-002~\cite{cen2025rynnvla} & VLA/World Model & LIBERO \\
\bottomrule
\end{tabular*}
\end{table}

\subsection{Experimental Setup}
\noindent\textbf{Target Policies.}
We evaluate \textsc{Chirp} on seven policy instances: OpenVLA-7B~\cite{kim2024openvla}, OpenVLA-OFT~\cite{kim2025oft}, $\pi_0$ and $\pi_{0.5}$~\cite{black2024pi0,pi05}, ACT~\cite{zhao2023aloha}, DreamerV3~\cite{hafner2023dreamerv3}, and RynnVLA-002~\cite{cen2025rynnvla}. Table~\ref{tab:target_policies} maps each policy to its action-generation mechanism and native task.

\noindent\textbf{Implementation.}
Unless stated otherwise, experiments use the HMAC/SHAKE profile from Section~\ref{sec:method}, with $\eps=0.5$, $B_{\mathrm{pool}}=[1,4]$\,Hz, sweep period $P=128$ steps, and minimum sweep width $\Delta_{\min}=1$\,Hz. We specify thresholds and group sizes for each protocol and identify retrospective analyses separately. Complete implementation and reproducibility settings are provided in Appendix~\ref{sec:app:repro}.

\noindent\textbf{Evaluation Metrics.}
We measure task utility by success rate (SR) for manipulation and by episode return for Walker Walk~\cite{tunyasuvunakool2020dmcontrol}. For a claimed deployment, we report the area under the receiver operating characteristic curve (AUC), true-positive rate (TPR), and false-positive rate (FPR)~\cite{cox2008digital,fawcett2006roc}. Depending on the test, negatives are unmarked streams or wrong-key queries. A per-query FPR does not measure the probability of a false match across a registry.

A subscript $m$ denotes the number of episodes per verification decision. Resampled groups reuse episodes and are not independent runs. Where paired simulation outcomes are available, we report 95\% bootstrap intervals~\cite{efron1986bootstrap} and exact McNemar tests~\cite{mcnemar1947note}. For manipulation, the embedding and removal budget is $\Delta_U=10$ percentage points unless stated otherwise.

\begin{figure}[tbp]
\centering
\includegraphics[width=\columnwidth]{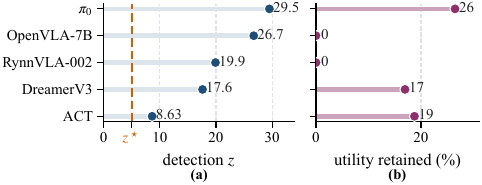}
\caption{Candidate-pool suppression: (a) correct-key scores relative to
$z^\star=5$; (b) marked utility retained relative to no attack.}
\label{fig:mainevidence}
\end{figure}

\subsection{RQ1: Effectiveness}
\label{sec:exp:coverage}

RQ1 asks whether correct-key verification succeeds across ac\-tion-gen\-er\-a\-tion families and how \textsc{Chirp} compares with latent watermarking, CoNoCo, and alternative action-stream carriers.

\noindent\textbf{Cross-Family Verification.} We apply \textsc{Chirp} to five ac\-tion-gen\-er\-a\-tion families through the same post-decoder interface (Table~\ref{tab:mainbreadth} and Fig.~\ref{fig:mainevidence}a). The evaluation covers $7$-DoF VLA control, $14$-DoF bimanual control, and DreamerV3 on Walker Walk. Every reported correct-key score exceeds the fixed threshold $z^\star=5$, ranging from $8.63$ to $29.5$. Therefore, correct-key verification succeeds across all five evaluated families.
\begin{table}[tbp]
\centering
\footnotesize
\caption{Cross-family verification ($z^\star=5$).}
\label{tab:mainbreadth}
\setlength{\tabcolsep}{3.8pt}
\begin{tabular*}{\columnwidth}{@{\extracolsep{\fill}}llc@{}}
\toprule
Policy/task & Family & Correct-key $z$ \\
\midrule
OpenVLA-7B/LIBERO-Spatial & Token & $26.70$ \\
$\pi_0$/LIBERO-Spatial & Flow & $29.50$ \\
ACT/ALOHA & Regression & $8.63$ \\
DreamerV3/Walker Walk & World model & $17.60$ \\
RynnVLA-002/LIBERO-Object & Unified VLA/WM & $19.90$ \\
\bottomrule
\end{tabular*}
\end{table}
We additionally test a deterministic OpenVLA-OFT L1-regression policy with no stochastic sampling or exploration noise. Across two LIBERO-Spatial tasks and ten initial states per task, clean and marked executions succeed on $20/20$ and $19/20$ episodes. AUC and TPR are $1.000$ for both single-episode and eight-episode verification. Together, these results support architecture-independent verification across five ac\-tion-gen\-er\-a\-tion families, including a deterministic policy, without sampler or policy-weight access.

\noindent\textbf{Comparison with Watermarking Baselines.} Among prior robot watermarking methods, latent watermarking is the only method compatible with a same-checkpoint comparison on $\pi_{0.5}$. Latent watermarking operates on the flow sampler exposed by $\pi_{0.5}$, limiting its applicability to flow- or diffusion-based policies. We compare it with \textsc{Chirp} on this checkpoint and include a fixed sine as a separate post-decoder control.

\label{sec:exp:latentcomparison}
\noindent\emph{\underline{Latent watermarking.}} Latent watermarking~\cite{liu2026watermark} marks the Gaussian seed of a flow- or diffusion-based action generator and applies model-based MAP verification. We compare it with \textsc{Chirp} on $\pi_{0.5}$/LIBERO-10 using the same checkpoint, clean baseline, and matched initializations. Clean, latent-watermarked, and \textsc{Chirp}-watermarked executions achieve $85\%$, $84\%$, and $86\%$ success (Table~\ref{tab:mainlatent}). Neither change is significant because both confidence intervals include zero and McNemar $p\geq0.42$. Both methods achieve AUC and aggregated TPR near $1.000$. Thus, \textsc{Chirp} matches latent watermarking where both apply, while extending verification to token-based, regression-based, and deterministic policies.

\begin{table}[tbp]
\centering
\footnotesize
\caption{Same-checkpoint comparison on $\pi_{0.5}$ ($N=100$).}
\label{tab:mainlatent}
\setlength{\tabcolsep}{3pt}
\begin{tabular*}{\columnwidth}{@{\extracolsep{\fill}}lccc@{}}
\toprule
Method & SR C$\to$M & $\Delta$SR (pp, 95\% CI) & AUC$_1$/TPR$_{16}$ \\
\midrule
Latent watermark & $85\!\to\!84$ & $-1\ [-11,+9]$ & $0.9999/1.000$ \\
\textsc{Chirp} & $85\!\to\!86$ & $+1\ [-7,+9]$ & $1.0000/1.000$ \\
\bottomrule
\end{tabular*}
\end{table}

Table~\ref{tab:latentcmp} in Appendix~\ref{sec:app:baseline-details} compares runs with and without a one-step control delay. Its undelayed \textsc{Chirp} baseline used no minimum sweep width (82/100 successes); Table~\ref{tab:mainlatent} uses a 1\,Hz minimum (86/100). The predeclared lag search retains \textsc{Chirp}'s single-episode AUC and TPR at $1.000$, whereas latent MAP obtains AUC $0.7976$ and TPR$_1$ $0.0100$ on one delayed chunk. Aggregating 16 latent chunks raises them to $0.9995$ and $0.9896$. Verification takes $2.1$\,ms per \textsc{Chirp} action stream, compared with $216.9$\,s and $7.98$\,GiB per latent chunk. Thus, under delay, \textsc{Chirp} retains episode-level verification while latent MAP requires aggregation and substantially more computation. Appendix~\ref{sec:app:repro} provides the protocol.

\noindent\emph{\underline{Fixed-sine control.}} On the same checkpoint and matched initializations, the fixed-sine watermark achieves $81\%$ success, compared with $85\%$ for the clean policy and $86\%$ for \textsc{Chirp}. The paired difference from clean is $-4$ percentage points (95\% CI $[-11,+3]$ points). Under clipping, exponential moving average (EMA), jitter, and delay, \textsc{Chirp} retains episode-level AUC and TPR of $1.000$, whereas the fixed sine obtains AUC $0.939$--$0.961$ and TPR $0.130$--$0.421$ (Appendix~\ref{sec:app:baseline-details}, Table~\ref{tab:outputbaseline}). Both reach AUC and TPR of $1.000$ after aggregating 16 episodes. Because both use the same post-decoder interface, the difference shows that the episode-specific chirp provides stronger single-episode verification under these transformations.

\input{sections/05_carriers}

\subsection{RQ2: Fidelity and Behavioral Stealthiness}
\label{sec:exp:fidelity}

We measure how marking affects task success and how large the perturbation is relative to natural action variation.

\noindent\textbf{Task Fidelity.}
At the default strength ($\eps=0.5$), clean and marked $\pi_{0.5}$ executions succeeded on 85 and 86 of 100 LIBERO-10 initializations, respectively. The paired change was $+1$ percentage point (95\% CI $[-7,+9]$), within the predeclared tolerance of $\pm10$ percentage points.

\begin{figure}[tbp]
\centering
\includegraphics[width=\columnwidth]{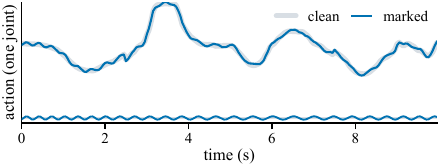}
\caption{Clean and marked actions at the default strength ($\eps=0.5$). The lower trace
shows the watermark at the same scale.}
\label{fig:action-overlap}
\end{figure}

\noindent\textbf{Watermark Stealthiness.}
We evaluate behavioral stealthiness by measuring the watermark relative to natural action variation at the strength $\eps=0.5$. Across six continuous action dimensions, the RMS and peak amplitudes are $0.11$ and $0.16$ times the corresponding clean standard deviations. Figure~\ref{fig:action-overlap} shows that the clean and marked actions overlap at the scale of their natural variation. These measurements show that the watermark remains small relative to clean action variation.

\noindent\textbf{Sensitivity to Watermark Strength.}
\label{sec:exp:mainstrength}
On LIBERO-Spatial, doubling $\eps$ from $0.5$ to $1$ raised the correct-key score for both OpenVLA and $\pi_0$ (20 episodes per setting, Table~\ref{tab:eps}). In a separate study with 100 paired starts, OpenVLA achieved $82\%$ success both without marking and at $\eps=1$. The 95\% CI for the difference, $[-9,+8]$ percentage points, fell within the task-utility tolerance (Table~\ref{tab:openvla-paired}a).

\subsection{RQ3: Deployment and Audit Practicality}
\label{sec:exp:practicality}

RQ3 evaluates whether \textsc{Chirp} remains practical under different audit inputs, deployment conditions, and attributions.

\begin{figure}[tbp]
\centering
\includegraphics[width=\columnwidth]{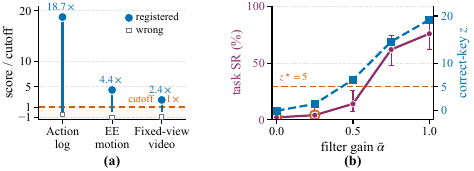}
\caption{Verification across audit inputs and under causal removal. (a) Registered- and wrong-key scores relative to cutoffs. (b) OpenVLA utility and correct-key score ($N=50$ per gain). Below-threshold settings retain at most $4\%$ success.}
\label{fig:tiers-pareto}
\end{figure}

\noindent\textbf{Three Audit Inputs.}
\label{sec:exp:additional}
On the same 30 marked episodes, the registered key exceeded its cutoff for action logs ($z=93.7$), recorded end-effector motion ($z_Q=22.0$), and fixed-view video ($z_Q=12.2$). A wrong key fell below each cutoff (Figure~\ref{fig:tiers-pareto}a). In a separate simulation with visible motion, background stabilization and eight-episode aggregation gave claimed-key TPRs of 0.999 and 0.969 under one- and three-pixel jitter. Searching 33 keys requires a different cutoff (Appendix~\ref{sec:app:video-distortion}).

\noindent\textbf{Lossy Observation and Timing Alignment.}
We test whether verification remains reliable when action logs are corrupted by noise or timing errors. We evaluate white and colored noise, phase jitter, bounded delay, and asynchronous frame drops. Table~\ref{tab:lossy} reports the results. At the strongest evaluated noise and jitter levels, correct-key scores remain above $z^\star=5$. Delay and frame drops disrupt direct alignment, but the predeclared delay and timestamp searches restore scores to at least $25.1$ and $17.6$, respectively. Thus, \textsc{Chirp} remains verifiable under the evaluated losses with the corresponding alignment procedure. Appendix~\ref{sec:app:repro} gives the complete protocol.

\begin{table}[tbp]
\centering
\small
\caption{Correct-key scores under observation loss ($z^\star=5$).}
\label{tab:lossy}
\begin{tabular}{@{}llc@{}}
\toprule
Channel & Magnitude & $z$ $\uparrow$ \\
\midrule
White noise & $0.5/1/2\,\sigma$ & $22.9/18.2/11.4$ \\
In-band colored noise & $0.5/1/2\,\sigma$ & $22.5/17.7/10.7$ \\
Phase jitter & $0.5/1/2$ steps & $24.3/20.0/8.8$ \\
Fixed delay, no search & $1/2/3$ steps & $17.9/0.9/{-}12.6$ \\
\quad With delay search & $1/2/3$ steps & $25.4/25.4/25.1$ \\
Asynchronous frame drop & $p{=}0.1/0.25/0.5$ & $-1.0/1.2/1.7$ \\
\quad With timestamps & $p{=}0.1/0.25/0.5$ & $23.8/21.1/17.6$ \\
\bottomrule
\end{tabular}
\end{table}

\noindent\textbf{Safety Projection.}
The verifier detected the watermark in every sampled group of 16 marked episodes after command clipping at the simulator's native limit or either tighter limit (FPR $\leq 0.00361$, Table~\ref{tab:projection-check}).

\begin{figure}[tbp]
\centering
\includegraphics[width=0.98\columnwidth]{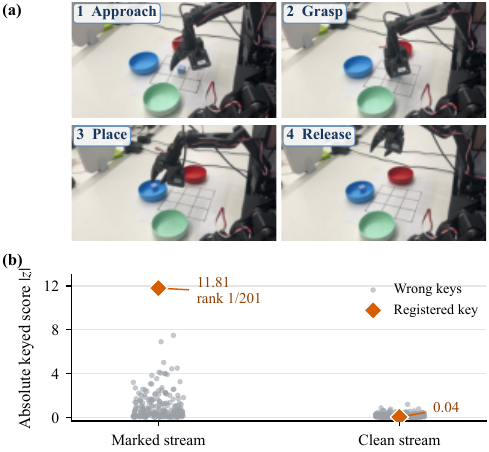}
\caption{Physical-robot execution and keyed verification.
(a) Stages of a marked pick-and-place execution.
(b) Scores for the deployment key and $200$ wrong keys.}
\label{fig:realrobot-evidence}
\end{figure}

\noindent\textbf{Physical-Robot Deployment.}
\label{sec:exp:realrobot}
A cloud endpoint served $\pi_{0.5}$ to a $6$-DoF research arm at $30$\,Hz. The arm completed $14/20$ clean and $15/20$ marked picks. On two logs of $8{,}900$ issued commands each, the registered key scored $z=-0.04$ on the clean stream and $z=11.81$ on the marked stream, ranking first among 201 candidates on the latter (Figure~\ref{fig:realrobot-evidence}).

On \mbox{PiPER-X}, ACT issued joint commands at $10$\,Hz. Across 20 pairs of runs from matched initial conditions, the arm placed a pen in a cup in $19/20$ clean runs ($95\%$) and $18/20$ marked runs ($90\%$). The registered key scored $z=27$ on the marked stream and ranked first among 201 candidates. For each arm, we ranked the keys using the full marked action log (Appendix~\ref{sec:exp:realrobotdetail}).

\noindent\textbf{Frozen Verifier Transfer across Task Suites.}
We calibrated the action-stream verifier on LIBERO-10 and tested it without removal on LIBERO-Spatial, Object, and Goal. Across 300 marked and 300 clean episodes, the verifier detected every sampled 16-episode marked group in all three suites (pooled clean FPR $0.87\%$). Appendix~\ref{sec:exp:nativechunk-taskshift} describes this cohort. We use a separate set of matched runs to isolate the effect of chunk deletion in RQ4.

\noindent\textbf{Registry and Multi-Bit Attribution.}
On one marked action stream, the registered key ranked first among $2{,}001$ candidates ($z=25.6$). As an alternative to searching the registry, we decoded a 16-bit deployment identifier without bit errors over 20 closed-loop episodes (Appendix~\ref{sec:exp:multibit}). Endpoint and device tags in disjoint bands yielded scores of $41.2$ and $34.7$, with near-zero cross-detection.

\subsection{RQ4: Robustness}
\label{sec:exp:mainremoval}

We compare the task cost of sustained filtering with that of modifying individual action chunks, then test causal removal, replay, and keyless presence detection.

\noindent\textbf{Sustained Filtering.}
A causal band-stop filter on $[1,4]$\,Hz reduced clean and marked success by $60$ and $59$ percentage points. Applying the same filter to $[5,8]$\,Hz cost only $5$ and $2$ points (Table~\ref{tab:mainpool}). The similar losses with and without a watermark indicate that the filter also removes task-relevant commands.

\begin{table}[tbp]
\centering
\small
\caption{Closed-loop candidate-pool intervention.}
\label{tab:mainpool}
\setlength{\tabcolsep}{4pt}
\begin{tabular*}{\columnwidth}{@{\extracolsep{\fill}}llcc@{}}
\toprule
Intervention & Stream & SR & $\Delta$SR (pp, 95\% CI) \\
\midrule
\multirow{2}{*}{none}
 & clean  & $85\%$ & reference \\
 & marked & $86\%$ & reference \\
\addlinespace[1pt]
\multirow{2}{*}{notch $[1,4]$\,Hz}
 & clean  & $\mathbf{25\%}$ & $\mathbf{-60}\;[-70,-49]$ \\
 & marked & $\mathbf{27\%}$ & $\mathbf{-59}\;[-69,-48]$ \\
\addlinespace[1pt]
\multirow{2}{*}{notch $[5,8]$\,Hz}
 & clean  & $80\%$ & $-5\;[-13,+3]$ \\
 & marked & $84\%$ & $-2\;[-10,+6]$ \\
\bottomrule
\end{tabular*}
\end{table}

\noindent\textbf{Cross-Suite Candidate-Pool Transfer.}\label{sec:exp:xsuite-causal} We test if the $[1,4]$\,Hz candidate pool selected on LIBERO-10 remains task-coupled on unseen task suites. Without repeating frequency selection, we apply the same causal intervention to LIBERO-Spatial, Object, and Goal ($N=100$ per condition). Candidate-pool attenuation reduces clean and marked success by $27$--$59$ percentage points in every suite (all $p\leq4.1\times10^{-9}$), whereas attenuation of the $[5,8]$\,Hz control band changes success by at most $7$ points (all $p\geq0.19$). Thus, under the same robot and control configuration, the selected pool remains task-coupled across three unseen suites. In separate simulations, attenuating this band reduced success by 55--60 percentage points across wrist loads and 48--58 points across object masses. Without filtering, all six settings yielded TPR$_{16}=1$ and FPR$_{16}\leq0.00279$ (Table~\ref{tab:wrist-check}).

\begin{table}[tbp]
\centering
\footnotesize
\caption{Change in success rate under cross-suite attenuation
(percentage points, clean/marked).}
\label{tab:xsuite-causal}
\setlength{\tabcolsep}{4pt}
\begin{tabular*}{\columnwidth}{@{\extracolsep{\fill}}lcc@{}}
\toprule
Suite & $[1,4]$\,Hz pool & $[5,8]$\,Hz control \\
\midrule
Spatial & $-58/-59$ & $-7/0$ \\
Object  & $-41/-36$ & $-1/+2$ \\
Goal    & $-27/-32$ & $0/0$ \\
Pooled  & $-42/-42$ & $-3/+1$ \\
\bottomrule
\end{tabular*}
\end{table}

\noindent\textbf{Cross-Policy Candidate-Pool Transfer.}\label{sec:exp:inloop} We apply the same intervention to three other policies. Online candidate-pool attenuation reduces success from $68\%$ to $18\%$ for $\pi_0$, from $80\%$ to $0\%$ for OpenVLA, and from $60\%$ to $12\%$ for ACT (Table~\ref{tab:maininloop}). Appendix~\ref{sec:exp:pooltransfer} reports an independent frequency-selection experiment on a DreamerV3 walker.

\begin{table}[tbp]
\centering
\footnotesize
\caption{Task success under causal candidate-pool attenuation. Dashes mark pairs not compared.}
\label{tab:maininloop}
\setlength{\tabcolsep}{3.7pt}
\begin{tabular*}{\columnwidth}{@{\extracolsep{\fill}}lccc@{}}
\toprule
Attack & $\pi_0$ & OpenVLA & ACT \\
\midrule
No attack & $68\%$ & $80\%$ & $60\%$ \\
Low-pass at band edge & $0\%$ & --- & $12\%$ \\
Notch $[0.5,2]$\,Hz & $2\%$ & $0\%$ & --- \\
Notch $[1,4]$\,Hz & $18\%$ & $0\%$ & $12\%$ \\
\bottomrule
\end{tabular*}
\end{table}

\noindent\textbf{Broad and Targeted Attenuation.}
We compare candidate-pool attenuation with attacks that target the carrier selectively. Broad filtering reverses without removing the signed correlation, reducing one-sided TPR$_8$ to $0.0002$, while the two-sided verifier retains TPR$_8=0.827$. A fixed $[2,3]$\,Hz notch retains AUC$_1=0.9988$ and TPR$_8=1.000$, while segment-wise peak tracking leaves correct-key scores of at least $8.47$ (Appendix~\ref{sec:exp:adv}). The fixed notch and peak tracker therefore left detectable evidence, while broad filtering reduced task utility and reversed the sign of the correlation.

\begin{figure}[tbp]
\centering
\includegraphics[width=\columnwidth]{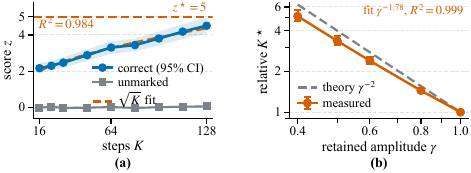}
\caption{Correct-key accumulation and observation length under attenuation.}
\label{fig:theoryalignment}
\end{figure}

\noindent\textbf{Empirical Agreement with Theory.}\label{sec:exp:theoryalignment-main} We test whether correct-key scores grow as $\sqrt K$ (Theorem~\ref{thm:c2}) and the required action steps $K^\star$ scale as $\gamma^{-2}$ under attenuation (Theorems~\ref{thm:c4} and~\ref{thm:c5}; Figure~\ref{fig:theoryalignment}). Across $80$ held-out streams, the mean correct-key score fits $a\sqrt K+b$ with $R^2=0.984$, while the unmarked mean remains near zero. Across $12$ long streams, the steps needed to reach mean $z=5$ scale as $\gamma^{-1.78}$ with $R^2=0.999$, close to the predicted exponent of $-2$. Thus, correct-key evidence accumulates with observation length, while attenuation increases the steps required for verification.

\noindent\textbf{Current-Chunk Removal.}\label{sec:exp:selective} We next evaluate a key-blind attacker that observes each complete $50$-action $\pi_{0.5}$ chunk but no future chunks. It either deletes the chunk's representable $[1,4]$\,Hz components or estimates and subtracts a signal from the public chirp family. Using a frozen $m=16$ verifier, we evaluate $50$ clean and marked episodes per condition. As shown in Table~\ref{tab:nativechunk}, both chirp-fitting variants retain TPR$_{16}=1.000$, while pool-bin deletion retains TPR$_{16}=0.725$. FPR$_{16}$ remains below $0.0041$ in every condition.
\begin{table}[tbp]
\centering
\footnotesize
\caption{Current-chunk removal with a frozen $m=16$ verifier
($N=50$ per condition).}
\label{tab:nativechunk}
\setlength{\tabcolsep}{3.2pt}
\begin{tabular*}{\columnwidth}{@{\extracolsep{\fill}}lccc@{}}
\toprule
Condition & Clean/marked SR & TPR$_{16}$ $\uparrow$ &
FPR$_{16}$ $\downarrow$ \\
\midrule
No attack & $84\%/78\%$ & $1.000$ & $0.0040$ \\
Pool-bin deletion & $74\%/74\%$ & $0.725$ & $0.0001$ \\
Chirp fit, gain $1.0$ & $74\%/88\%$ & $1.000$ & $0.0038$ \\
Chirp fit, gain $1.5$ & $72\%/84\%$ & $1.000$ & $0.0000$ \\
\bottomrule
\end{tabular*}
\end{table}
On deterministic OpenVLA-OFT, all $20$ clean and $20$ marked executions remain successful under pool-bin deletion. The attack lowers AUC$_1$ to $0.743$, while eight-episode aggregation gives AUC$_8=0.969$ and TPR$_8=0.689$ at $1\%$ FPR. Thus, current-chunk access weakens but does not eliminate grouped verification. Appendix~\ref{sec:exp:nativechunk} provides the complete results.

In the matched transfer study, chunk deletion left marked success nearly unchanged ($90.3\%$ to $90.7\%$) but reduced detection to $9.1\%$ at the default $\eps=0.5$ and $m=16$ (FPR $0.144\%$). At $\eps=1$, a separately calibrated 32-episode verifier detected $95.2\%$ at $0.017\%$ FPR with a median $217.4$\,s of actions. At this strength, deletion cost $2.3$ percentage points of marked success (95\% CI $[-1.7,+7.0]$, Table~\ref{tab:paired-removal}).

\noindent\textbf{Deletion from OpenVLA Logs.}
OpenVLA-7B issues one action per query, so we deleted the candidate-band bins from 50-step blocks of recorded commands. Raising $\eps$ from $0.5$ to $1$ increased 16-episode detection from $52.6\%$ to $98.7\%$ at the same measured FPR of $2.05\%$ (Table~\ref{tab:openvla-paired}b).

\noindent\textbf{Verifier-Aware Causal Removal.}
We evaluate two key-blind causal removers using only current and past released actions. A residual temporal remover is trained to reduce episode-level and grouped verification scores while limiting action changes, whereas a causal ridge remover estimates and subtracts public chirp candidates. The learned remover leaves TPR$_{16}=0.9999$ at FPR $0.0008$, while clean and marked success fall by $20$ and $18$ percentage points. At a ridge setting that preserves $84\%$ task success, over-subtraction reverses the signed score, but the two-sided verifier retains TPR$_8=0.999$. Figure~\ref{fig:tiers-pareto}(b) shows the same trade-off on OpenVLA: settings that suppress verification retain at most $4\%$ task success. Appendix~\ref{sec:exp:adaptive} provides the remover constructions and complete results. Appendix~\ref{sec:app:history-causal} also tests causal removers trained on marked executions alone.


\noindent\textbf{Fresh-Challenge Replay.}
We tested whether a watermark copied from the preceding episode would verify under a fresh nonce. The verifier accepted all 20 genuine four-episode groups and rejected all 20 groups carrying copied watermarks (Table~\ref{tab:freshchallenge}).

\noindent\textbf{Keyless Presence Detection and Partial Marking.}\label{sec:exp:keyless} We test whether an adversary without the deployment key can detect watermark presence while knowing the public configuration. All detectors require known-clean streams, which are difficult to obtain when the adversary does not know which executions are marked. At $K=128$, keyless TPR is $0.72$--$1.00$ at $5\%$ FPR, but the detectors neither recover the deployment key nor identify the source deployment. Marking only a key-derived fraction of chunks reduces detectability: at a fraction of $0.125$, GLRT and forest AUC decrease from $0.908/0.998$ to $0.527/0.623$. Grouped verification retains TPR$_{16}=1.000$, single-episode TPR is $0.815$, and task success remains $0.88$. Partial marking thus trades lower keyless detectability for a longer observation window. Appendix~\ref{sec:exp:keylessdetail} provides the complete results.

%% file: sections/05_carriers.tex
\noindent\emph{CoNoCo on a stochastic walker.}\label{sec:exp:carriers}
CoNoCo~\cite{conoco2025} marks noise sampled by a stochastic policy. On a public DreamerV3 Walker Walk checkpoint~\cite{schaefer2026kinematic}, we tested CoNoCo and \textsc{Chirp} with their respective verifiers on 100 episodes per condition (Table~\ref{tab:conoco}a). Its clean return was 960, compared with 479 for the Walker checkpoint in Table~\ref{tab:band}. At $\eps=0.5$, \textsc{Chirp}'s single-episode AUC was 0.962, versus 0.732 and 0.749 for CoNoCo's native and shared bands. The corresponding FPRs were 0.05, 0.00, and 0.01. All paired return intervals included zero change from clean. The control band also affected return on this checkpoint (Appendix~\ref{sec:app:conoco-details}).

\begin{table}[tbp]
\centering\small
\caption{CoNoCo and action-stream carrier baselines.}
\label{tab:conoco}
{\footnotesize\textbf{(a) DreamerV3 / Walker Walk}\par}
\begin{tabular*}{\columnwidth}{@{\extracolsep{\fill}}lrrcc@{}}
\toprule
& & & \multicolumn{2}{c@{}}{TPR/FPR} \\
\cmidrule(l){4-5}
Method & Return & AUC$_1$ & $m=1$ & $m=16$ \\
\midrule
Clean & 960.01 & -- & -- & -- \\
\textsc{Chirp}, 0.25 & 959.27 & 0.870 & 0.22/0.05 & 1.000/0.0133 \\
\textsc{Chirp}, 0.50 & 956.57 & 0.962 & 0.71/0.05 & 1.000/0.0133 \\
CoNoCo, native & 959.47 & 0.732 & 0.01/0.00 & 0.942/0.0127 \\
CoNoCo, shared & 960.90 & 0.749 & 0.03/0.01 & 0.858/0.0046 \\
\bottomrule
\end{tabular*}

{\footnotesize\textbf{(b) $\pi_{0.5}$ / LIBERO-10}\par}
\begin{tabular*}{\columnwidth}{@{\extracolsep{\fill}}lrrr@{}}
\toprule
 & Original & \multicolumn{2}{c@{}}{Time-warped} \\
\cmidrule(l){3-4}
Carrier & TPR$_{16}$ & TPR$_{16}$ & FPR$_{16}$ \\
\midrule
\textsc{Chirp} & 1.000 & 1.000 & 0.0000 \\
Pseudorandom, band-limited & 1.000 & 0.426 & 0.0000 \\
DSSS, band-limited & 1.000 & 0.635 & 0.0000 \\
DSSS, wideband & 1.000 & 0.891 & 0.0056 \\
Frequency hopping & 1.000 & 0.019 & 0.0000 \\
\bottomrule
\end{tabular*}
\end{table}

\noindent\emph{Carrier choice on a manipulation policy.}
On $\pi_{0.5}$/LIBERO-10, we compared the chirp with keyed pseudorandom excitation, direct-sequence spread spectrum (DSSS) in two bandwidths, and frequency hopping using 20 clean and 20 marked recordings per carrier. All five verified every 16-episode group on the original recordings. With the same time warp and a fixed, zero-lag 32-decoy scorer, only the chirp retained that detection rate at an eight-step displacement (Table~\ref{tab:conoco}b). Appendix~\ref{sec:app:carrier-timing} reports the timing sweep.

%% file: sections/06_discussion_usenix.tex
\label{sec:discussion}

\noindent \textbf{Calibration Reuse.}
The LIBERO-10 pool passed the same closed-loop checks on three other suites at the same control rate. It also passed with three simulated wrist loads known to the controller and, separately, with objects up to four times their nominal mass (Table~\ref{tab:wrist-check}). An independent walker calibration selected the same band, but a second Walker Walk checkpoint failed the control-band check (Appendix~\ref{sec:app:conoco-details}).

When the task mix, policy, or payload changes, we recheck the existing pool against both utility baselines. If it fails, or if the embodiment, controller, command limits, or control rate changes, we repeat band selection. A change in audit channel or registry size calls for a new detector calibration even if the band remains suitable.

\noindent \textbf{Attribution Scope.}
A match links commands to a key at a managed endpoint or in trusted firmware (Section~\ref{sec:threat}). A command log records what the endpoint issued, while an independently recorded trajectory can corroborate what the robot did.

\section{Related Work}


\noindent \textbf{Internal Mechanism Watermarks.}
Neural-network watermarks establish model ownership through weights, learned representations, or triggered behavior~\cite{uchida2017embedding,adi2018turning,jia2021entangled,chen2021temporal,sun2026guardvla,gao2026pathmark}, while generative-media watermarks modify token, pixel, or latent statistics~\cite{kirchenbauer2023watermark,christ2024undetectable,fernandez2023stable,wen2023treering}. Visual fidelity can be assessed against a reference image~\cite{tang2025slidecoder}, whereas task fidelity in robotics depends on closed-loop performance. Recent robot-policy methods are tied to specific action-gen\-er\-a\-tion mechanisms: CoNoCo modifies stochastic policy noise~\cite{conoco2025}; latent watermarking marks the Gaussian seed of flow- or diffusion-based generators~\cite{liu2026watermark}. Such dependence on policy internals, retraining, or sampler access limits their applicability across ac\-tion-gen\-er\-a\-tion families. \textsc{Chirp} instead places provenance in the shared post-de\-cod\-er action stream, covering deterministic and stochastic policies without retraining or accessing policy internals. 


\noindent \textbf{External Behavior Watermarks.}
Dynamic control watermarks inject private actuator excitation and verify the resulting plant response to detect sensor, control, or replay attacks~\cite{satchidanandan2017dynamic,porter2021timevarying,tang2021dynamicmdp,aftabi2026dynamark}. These methods commonly require a model of the plant dynamics to relate actuator inputs to physical responses and focus on control-integrity verification. Agent-trajectory watermarks encode provenance in high-level decisions or textual traces~\cite{huang2026agentmark,gao2026trace}.
\textsc{Chirp} differs in both objective and carrier: it embeds keyed provenance directly into continuous robot actions and uses closed-loop calibration to select a task-coupled carrier band. This design requires no plant model and supports verification from action logs, recorded end-effector motion, or fixed-view video.

%% file: sections/07_conclusion_usenix.tex
\label{sec:conclusion}

\textsc{Chirp} lets auditors verify which endpoint or device issued a robot's commands. By marking actions after decoding, we used the same interface across five action-generation families. On each of two physical arms, the registered key ranked first among 201 candidates on the marked action log.

%% file: sections/16_ethics.tex
\label{sec:ethical-considerations}

\noindent\textbf{Intended Use.} A deployment mark can help an auditor investigate a disputed execution. An attribution decision should account for the false-match rate of the actual search procedure and independent records of the event.

\noindent\textbf{Experimental Safety.} We used public benchmarks and two physical arms in research settings. The $6$-DoF arm performed pick-and-place with its action limits and emergency-stop path active. \mbox{PiPER-X} performed a pen-in-cup task with command clipping. The study involved no human subjects or personal data and did not interact with third-party production systems.

\noindent\textbf{Risks and Safeguards.} A watermark could enable tracking beyond the agreed audit purpose. Operators should disclose its use, restrict access to keys and the registry, validate task performance before deployment, and provide a way to disable marking. Fresh challenges and single-use nonces limit replay.


%% file: sections/15_open_science.tex
\label{sec:open-science}

We will release the source code for \textsc{Chirp} upon acceptance. For questions, please email \href{mailto:ygaodj@connect.ust.hk}{\nolinkurl{ygaodj@connect.ust.hk}}.

%% file: sections/08_appendix.tex
\FloatBarrier
\section{Formal Guarantees and Proofs}
\input{sections/09_theory_appendix}

\FloatBarrier
\section{Additional Experimental Evidence}
\label{sec:app:extended-evaluation}
\input{sections/11_extended_experiments}

\FloatBarrier
\section{Reproducibility and Protocol Details}
\input{sections/10_repro_appendix}

\FloatBarrier
\section{Additional Deployment and Payload}
\label{sec:app:extended-method}
\input{sections/13_extended_method}

%% file: sections/09_theory_appendix.tex
\label{sec:app:proofs}

\subsection{Specificity and Detection Power}

\begin{theorem}[Asymptotic null distribution]\label{thm:c1}
Under $H_0$, let $g_k=p_k$ be the projection product in \eqref{eq:proj}. Assume $(g_k)$ is stationary with $\bbE[g_k]=0$ and a finite $(2+\delta)$ moment for some $\delta>0$. Let $\alpha(\ell)$ denote its strong-mixing coefficients and assume $\sum_{\ell=1}^{\infty}\alpha(\ell)^{\delta/(2+\delta)}<\infty$ and absolutely summable autocovariances. Define
\[
  \sigma_\infty^2
  =\sum_{\ell\in\mathbb{Z}}\mathrm{Cov}(g_0,g_\ell)>0 .
\]
Then $\sqrt K\,\bar p\Rightarrow\calN(0,\sigma_\infty^2)$. If $\hat\sigma_\infty$ consistently estimates the long-run standard deviation,
\[
  z_{\mathrm{LRV},K}
  :=\frac{\sqrt K\,\bar p}{\hat\sigma_\infty}
  \Rightarrow\calN(0,1).
\]
The per-stream statistic $z$ in \eqref{eq:z} instead satisfies $z\Rightarrow\calN(0,\sigma_z^2)$, where $\sigma_z^2=\sigma_\infty^2/\sigma_g^2$ and $\sigma_g^2=\mathrm{Var}(g_0)$. Alternatively, if $T_1,\ldots,T_E$ are i.i.d. zero-mean episode-level scores with finite nonzero variance, their studentized mean converges to $\calN(0,1)$ as $E\to\infty$.
\end{theorem}

\begin{proof}
By the mixing central limit theorem, $\sqrt K\,\bar p\Rightarrow\calN(0,\sigma_\infty^2)$ under the stated moment and dependence conditions. Slutsky's theorem gives the first standardized limit when $\hat\sigma_\infty\to_p\sigma_\infty$. The sample variance $\hat\sigma_p^2$ in \eqref{eq:z} consistently estimates only the marginal variance $\sigma_g^2$, so dividing by $\hat\sigma_p$ yields variance $\sigma_\infty^2/\sigma_g^2$. Applying the ordinary central limit theorem and Slutsky's theorem to the i.i.d. episode scores proves the final statement.
\end{proof}

\begin{remark}[Null calibration for a finite chirp]
\normalfont
Serial dependence can make $\sigma_\infty^2$ differ from the per-step variance $\sigma_g^2$. A het\-ero\-ske\-das\-tic\-i\-ty-and-au\-to\-cor\-re\-la\-tion-con\-sis\-tent estimator accounts for this dependence~\cite{newey1987hac}. A finite chirp can also make the projection products cyclostationary. We therefore calibrate the deployed score on held-out null streams processed by the same verifier. In the reported wrong-key trials, the standard deviation ranged from $0.6$ to $0.94$, and no score exceeded $z^\star=5$. A cutoff for a single key controls a different error rate from a cutoff for a search over multiple keys.
\end{remark}

\begin{theorem}[Power of coherent detection with projection]\label{thm:c2}
Assume $\sigma_j>0$ for every active coordinate with $M_j=1$, and interpret masked normalization only on these coordinates. Let
\[
  \eta_{c,K}:=\frac1K\sum_{k=0}^{K-1}c_k^2 ,
\]
\[
 \begin{aligned}
 \chi_k&:=
 \left(\Pi_{\mathcal A}(a_k+s^{\kappa,e}_k)-
 \Pi_{\mathcal A}(a_k)-s^{\kappa,e}_k\right)
 \oslash\sigma,\\
 \ell_{\Pi,K}&:=\frac1K\sum_{k=0}^{K-1}
 \langle\chi_k\odot M,d_{\kappa,e}\odot M\rangle c_k .
 \end{aligned}
\]
Under $H_1$ with \eqref{eq:embed}, the post-projection matched-filter mean is
\[
  \bar p=\bar p^{\mathrm{base}}
  +\eps\,\lVert d_{\kappa,e}\odot M\rVert^2\eta_{c,K}
  +\ell_{\Pi,K}.
\]
Moreover,
\[
 |\ell_{\Pi,K}|\leq L_{\Pi,K}:=
 \frac{\lVert d_{\kappa,e}\odot M\rVert}{K}
 \sum_{k=0}^{K-1}\lVert\chi_k\odot M\rVert |c_k| .
\]
Suppose the domain-separated direction is uniform and independent of the temporal template, and the base contribution has zero mean over the keyed randomness. Then
\[
 \bbE_\kappa[\bar p]\geq
 \frac{\eps q}{n}\bbE_\kappa[\eta_{c,K}]
 -\bbE_\kappa[L_{\Pi,K}]
 =:\delta_{\Pi,K},
 \qquad q=\lVert M\rVert^2.
\]
This is a key-averaged lower bound. For a fixed $(\kappa,e)$, define the post-projection mean shift
\[
 \delta_{\kappa,e,K}
 :=\bbE[\bar p-\bar p^{\mathrm{base}}\mid\kappa,e].
\]
If $\delta_{\kappa,e,K}$ is bounded below by a positive constant and the centered projection products obey a central limit theorem with finite positive long-run variance, the corresponding noncentrality is $\Omega(\sqrt K)$. When projection is inactive, $\chi_k=0$ and the ideal coherent term is exact.
\end{theorem}

\begin{proof}
Write the projected command as $\Pi_{\mathcal A}(a_k)+s_k^{\kappa,e}+\chi_k\odot\sigma$ and normalize it. The clean reference is the projected command. Substitution into \eqref{eq:proj} gives
\[
 p_k=p_k^{\mathrm{base}}
 +\eps\lVert d_{\kappa,e}\odot M\rVert^2c_k^2
 +\langle\chi_k\odot M,d_{\kappa,e}\odot M\rangle c_k .
\]
Averaging proves the decomposition. Cauchy--Schwarz and the triangle inequality give $|\ell_{\Pi,K}|\leq L_{\Pi,K}$. A uniform unit direction satisfies $\bbE_\kappa\lVert d_{\kappa,e}\odot M\rVert^2=q/n$. Independence of the direction and temporal-template streams therefore gives $\bbE_\kappa[\lVert d_{\kappa,e}\odot M\rVert^2\eta_{c,K}] =(q/n)\bbE_\kappa[\eta_{c,K}]$. Subtracting the worst signed projection term gives the lower bound. For a fixed key and nonce, dividing a positive constant realized mean shift by the $K^{-1/2}$ standard error gives the claimed $\Omega(\sqrt K)$ growth. For windows that cover the public sweep horizon, $\eta_{c,K}$ is close to $1/2$. The detector uses the exact discrete template.
\end{proof}

\begin{remark}
For $n=7$ and $M=[1^6,0]$, $q/(2n)\approx0.43$. Because the implementation normalizes the keyed direction before masking, this $q/n$ factor is the key-averaged realized power on active dimensions. The measured normalized recovered-strength ratios at the declared action hooks lay in $[0.95,1.06]$ across architectures, consistent with coherent accumulation at those hooks.
\end{remark}

\subsection{Filtering and Removal Coupling}

\begin{theorem}[LTI attenuation of the watermark component]\label{thm:c3}
Let $w$ be the finite normalized watermark sequence, zero-extended to an $\ell_2$ sequence, and let its in-band and out-of-band components be orthogonal: $w=w_{\mathrm{in}}+w_{\mathrm{out}}$, with $\lVert w_{\mathrm{out}}\rVert^2=\beta\lVert w\rVert^2$. Let $H$ be an LTI filter applied coordinatewise, with scalar frequency response satisfying $|H(f)|\le\bar\alpha$ throughout the public candidate pool $B_{\mathrm{pool}}$ and $|H(f)|\le1$ elsewhere. Then
\begin{equation}
  \frac{|\langle Hw,w\rangle|}{\lVert w\rVert^2}
  \le \bar\alpha(1-\beta)+\beta .
  \label{eq:c3raw}
\end{equation}
\end{theorem}

\begin{proof}
Let $W(f)$ denote the Fourier transform of $w$. Parseval's identity gives
\[
 |\langle Hw,w\rangle|
 =\left|\int H(f)|W(f)|^2\,df\right|
 \le\int |H(f)||W(f)|^2\,df .
\]
Splitting the integral inside and outside $B_{\mathrm{pool}}$ yields
\[
 |\langle Hw,w\rangle|
 \le\bar\alpha\lVert w_{\mathrm{in}}\rVert^2
   +\lVert w_{\mathrm{out}}\rVert^2
 =[\bar\alpha(1-\beta)+\beta]\lVert w\rVert^2 .
\]
\end{proof}

\begin{corollary}[Fixed-calibration score]\label{cor:c3}
If a detector divides the raw matched-filter numerator by a fixed positive scale $\sigma_0$ estimated independently of the attacked stream, then its watermark contribution obeys the same factor in \eqref{eq:c3raw}.
\end{corollary}

\begin{proof}
Dividing both sides of \eqref{eq:c3raw} by the same constant $\sigma_0$ preserves the inequality.
\end{proof}

\begin{remark}[Matched-filter response and score normalization]
\normalfont
The statistic in \eqref{eq:z} estimates its denominator from the attacked stream. A flat gain $\gamma>0$ multiplies both $\bar p$ and $\hat\sigma_p$ by $\gamma$, leaving $z$ unchanged. Theorem~\ref{thm:c3} bounds the coherent watermark component before score normalization. Figure~\ref{fig:tiers-pareto}(b) reports the measured task and verification outcomes.
\end{remark}

\begin{proposition}[Removal injects command deviation]\label{prop:removal}
Under the zero-extension and coordinatewise filter model of Theorem~\ref{thm:c3}, let $a=a_{\mathrm{in}}+a_{\mathrm{out}}$ be the clean normalized command split orthogonally over the candidate pool $B_{\mathrm{pool}}$, with $E_{\mathrm{pool}}=\lVert a_{\mathrm{in}}\rVert^2$. Let $w$ be the injected watermark with out-of-band energy fraction $\beta$. If $H$ has in-band gain at most $\bar\alpha$, then
\begin{equation}
 \lVert H(a+w)-a\rVert
 \ge (1-\bar\alpha)\sqrt{E_{\mathrm{pool}}}
 -\sqrt{\bar\alpha^2(1-\beta)+\beta}\,\lVert w\rVert .
 \label{eq:removal-sufficient}
\end{equation}
If the right-hand side exceeds the allowable command deviation $D_{\max}$ in this norm, the filter violates that tolerance.
\end{proposition}

\begin{proof}
Write $H(a+w)-a=(H-I)a+Hw$. Because $H$ is LTI, the in-band and out-of-band parts remain orthogonal. Parseval's identity and $|H(f)-1|\ge1-\bar\alpha$ on $B_{\mathrm{pool}}$ give
\[
 \lVert(H-I)a\rVert
 \ge\lVert(H-I)a_{\mathrm{in}}\rVert
 \ge(1-\bar\alpha)\sqrt{E_{\mathrm{pool}}}.
\]
The gain constraints also give
\[
 \lVert Hw\rVert^2
 \le[\bar\alpha^2(1-\beta)+\beta]\lVert w\rVert^2 .
\]
The reverse triangle inequality proves \eqref{eq:removal-sufficient}. The final statement follows from the definition of $D_{\max}$.
\end{proof}

\begin{remark}
The simpler condition $E_{\mathrm{pool}}>D_{\max}^2$ considers complete removal of the clean in-band component and omits the watermark term. For partial attenuation, the relevant bound is \eqref{eq:removal-sufficient}. Its norm includes the filter output on the full zero-extended sequence. Task success is a separate outcome measured in the closed-loop experiments.
\end{remark}

\subsection{Observation Complexity and Lossy Channels}

\begin{theorem}[Observation complexity]\label{thm:c4}
Let $\hat\sigma_\infty$ consistently estimate the positive long-run standard deviation $\sigma_\infty$, and define $z_{\mathrm{LRV},K}=\sqrt K\,\bar p/\hat\sigma_\infty$. Assume $z_{\mathrm{LRV},K}\Rightarrow\calN(0,1)$ under the centered null. For a fixed key and nonce under $H_1$, write $\delta_K=\bbE[\bar p\mid H_1,\kappa,e]$. Suppose $\delta_K\geq\delta>0$ over the planned horizons and
\[
 z_{\mathrm{LRV},K}-\frac{\delta_K\sqrt K}{\sigma_\infty}
 \Rightarrow\calN(0,1).
\]
For $\alpha_0,\beta_d\in(0,1/2)$, the asymptotic planning rule for false-attribution rate at most $\alpha_0$ and miss rate at most $\beta_d$ is
\begin{equation}
 K\ge
 \left[
 \frac{(\Phi^{-1}(1-\alpha_0)+\Phi^{-1}(1-\beta_d))\sigma_\infty}
 {\delta}
 \right]^2 .
 \label{eq:c4}
\end{equation}
When the baseline projection for this key and nonce has zero mean, $\delta_K$ equals the watermark shift $\delta_{\kappa,e,K}$ in Theorem~\ref{thm:c2}. With inactive projection this shift is $\eps\lVert d_{\kappa,e}\odot M\rVert^2\eta_{c,K}$. The bound $\delta_{\Pi,K}$ averages over keys. A particular key's miss rate depends on its realized shift.
\end{theorem}

\begin{proof}
The long-run-variance test uses the asymptotic null quantile $\Phi^{-1}(1-\alpha_0)$. In the Gaussian approximation under $H_1$, attaining miss probability at most $\beta_d$ requires noncentrality at least $\Phi^{-1}(1-\alpha_0)+\Phi^{-1}(1-\beta_d)$. Substituting the lower bound $\delta\sqrt K/\sigma_\infty$ for the noncentrality gives \eqref{eq:c4}. This rule estimates a within-episode horizon. The verifier in \eqref{eq:z} uses empirical null calibration.
\end{proof}

\begin{theorem}[Fixed-noise attenuation cost]\label{thm:c5}
Suppose a lossy observation channel multiplies the watermark mean shift by $\gamma\in(0,1]$, while the projection products have a positive long-run standard deviation $\sigma_\eta$ that does not depend on $\gamma$. Then the observation length needed to preserve the same noncentrality satisfies
\[
  K^\star(\gamma)=K^\star(1)/\gamma^2 .
\]
\end{theorem}

\begin{proof}
The noncentrality is $\gamma\delta\sqrt K/\sigma_\eta$. Holding it fixed while replacing $\gamma=1$ by $\gamma$ requires $\sqrt{K^\star(\gamma)}=\sqrt{K^\star(1)}/\gamma$.
\end{proof}

\begin{theorem}[Flat-gain invariance]\label{thm:c5prime}
If a positive scalar gain $\gamma$ multiplies every per-step projection product and $\hat\sigma_p>0$, the statistic $z$ in \eqref{eq:z} is unchanged. Let $s^\flat$ be the observed in-band residual projected on $d_{\kappa,e}$ and $c$ the template, with $\lVert s^\flat\rVert\lVert c\rVert>0$. The normalized statistic
\[
 \rho=\frac{\langle s^\flat,c\rangle}
 {\lVert s^\flat\rVert\lVert c\rVert},
 \qquad z_{\mathrm{coh}}=\rho\sqrt K,
\]
is also invariant to any constant positive in-band gain.
\end{theorem}

\begin{proof}
Replacing every $p_k$ by $\gamma p_k$ multiplies both $\bar p$ and $\hat\sigma_p$ by $\gamma$, so their ratio is unchanged. Replacing $s^\flat$ by $\gamma s^\flat$ likewise multiplies the numerator and denominator of $\rho$ by $\gamma$.
\end{proof}

\begin{remark}
This invariance assumes a constant gain across frequencies, an unchanged time base, and no added noise. With synthetic gain decreasing from $1$ to $0.1$, the fixed-calibration score fell from $25.6$ to $2.6$, while the coherence score stayed at $56.2$. For fixed-view pixel flow, coherence stayed at $5.9$ while the fixed-calibration score fell from $5.9$ to $-2.7$. Frequency-dependent gain or additive noise need not cancel in this way.
\end{remark}

\subsection{Fresh-Challenge Specificity}

\begin{theorem}[Fresh-challenge keyed specificity]\label{thm:crypto}
Let $F_\kappa$ be a secure pseudorandom function. Let $U$ denote the template produced by replacing each domain-separated output of $F_\kappa$ with an independent uniform value of the same length, while retaining the subsequent SHAKE256 expansion, rejection sampling, and template construction. For each challenge $e$, let $\mathcal P_0(e)$ be a predeclared family of stream distributions independent of $U$, and suppose detector calibration satisfies
\[
 \sup_{P\in\mathcal P_0(e)}
 \Pr_{X\sim P,\,U}\!\left[\mathsf{Detect}_{U}(X,e)=1\right]
 \le \alpha_0 .
\]
Let the auditor sample a fresh nonce $e$ that has not been used by the embedding oracle and enforce one-time use of that nonce. For any probabilistic polynomial-time adversary $\calB$ without $\kappa$ that outputs a stream for $e$ without receiving the owner's marked response for that nonce, if the distribution of $\calB(e)$ in the random-function hybrid belongs to $\mathcal P_0(e)$, then there exists a PRF distinguisher $\mathcal D^{\calB}$ with comparable running time such that
\[
 \Pr[\mathsf{Detect}_\kappa(\calB(e),e)=1]
 \le \alpha_0+\mathrm{Adv}^{\mathrm{prf}}_F(\mathcal D^{\calB}).
\]
\end{theorem}

\begin{proof}
The distinguisher $\mathcal D^{\calB}$ runs $\calB$ with its oracle and returns the detector's acceptance bit. Replacing the domain-separated evaluations of $F_\kappa$ with a random function changes this acceptance probability by at most $\mathrm{Adv}^{\mathrm{prf}}_F(\mathcal D^{\calB})$. In the random-function hybrid, the fresh template has the distribution of $U$ and is independent of the adversary's stream. By assumption, that stream distribution lies in $\mathcal P_0(e)$, so the calibration bound gives acceptance probability at most $\alpha_0$. Adding the hybrid gap proves the result.
\end{proof}

\begin{remark}[Replay boundary]
\normalfont
Theorem~\ref{thm:crypto} bounds a match against a \emph{fresh} template for stream distributions in $\mathcal P_0(e)$. Replaying an earlier stream with its original nonce repeats the original statistical test. Detecting that reuse requires a nonce registry or an authenticated record of earlier challenges. The fresh-challenge deployment profile instantiates $F_\kappa$ with HMAC-SHA-256. Persistent Track~2 tags do not use fresh challenges.
\end{remark}
\subsection{Why Removal Verification Uses Two Branches}

Removal verification aggregates $m$ episode challenges through \eqref{eq:absverify}. The following proposition gives the null moments of both branches and identifies the residual geometry each one detects.

\begin{proposition}[Grouped null and branch complementarity]
\label{prop:grouped}
Let $z_1,\ldots,z_m$ be independent episode scores. Under $H_0$ assume $z_i\sim\calN(0,\sigma_z^2)$ with $\sigma_z$ from Theorem~\ref{thm:c1}. Then
\[
 \begin{aligned}
 \bbE[C_m]&=\sigma_z\sqrt{2m/\pi}, &\quad
 \mathrm{Var}(C_m)&=\sigma_z^2m\left(1-2/\pi\right),\\
 \bbE[A_m]&=m\sigma_z\sqrt{2/\pi}, &\quad
 \mathrm{Var}(A_m)&=\sigma_z^2m\left(1-2/\pi\right),
 \end{aligned}
\]
so the two branches share a null scale but differ in centering by $\sigma_z\sqrt{2/\pi}\,(m-\sqrt{m})$. Suppose instead that episode $i$ carries mean residual $\mu_i$, so $z_i\sim\calN(\mu_i,\sigma_z^2)$. Then
\[
 \bbE\Big[\textstyle\sum_i z_i\Big]=\sum_i\mu_i,
 \qquad
 \bbE[A_m]=\sum_{i=1}^m h_{\sigma_z}(\mu_i),
\]
where
\[
 h_{\sigma_z}(\mu)
 =\sigma_z\sqrt{\frac{2}{\pi}}
   \exp\!\left(-\frac{\mu^2}{2\sigma_z^2}\right)
 +|\mu|\left[1-2\Phi\!\left(-\frac{|\mu|}{\sigma_z}\right)\right].
\]
The function $h_{\sigma_z}(\mu)$ depends only on $|\mu|$ and is strictly increasing in $|\mu|$. Hence $\bbE[A_m]>\bbE_0[A_m]$ whenever any $\mu_i\ne0$, irrespective of residual sign. For small $|\mu_i|/\sigma_z$,
\[
 \bbE[A_m]-\bbE_0[A_m]
 =\sum_{i=1}^m\frac{\mu_i^2}{\sigma_z\sqrt{2\pi}}
 +O\!\left(\sum_{i=1}^m\frac{\mu_i^4}{\sigma_z^3}\right).
\]
The coherent branch has noncentrality $|\sum_i\mu_i|/(\sigma_z\sqrt m)$, which vanishes whenever the residual signs cancel, while the fallback branch retains a sign-insensitive distributional shift.
\end{proposition}

\begin{proof}
Under $H_0$, $\sum_iz_i\sim\calN(0,m\sigma_z^2)$, so $C_m$ is half-normal with scale $\sigma_z\sqrt m$, giving mean $\sigma_z\sqrt m\cdot\sqrt{2/\pi}$ and variance $\sigma_z^2m(1-2/\pi)$. Each $|z_i|$ is half-normal with scale $\sigma_z$, and summing $m$ independent copies gives $\bbE[A_m]=m\sigma_z\sqrt{2/\pi}$ and $\mathrm{Var}(A_m)=m\sigma_z^2(1-2/\pi)$. Under the shifted model, linearity of expectation gives the mean of the signed sum, while the standard folded-normal formula gives $\bbE|z_i|=h_{\sigma_z}(\mu_i)$. Differentiating with respect to $|\mu_i|$ shows that this expectation is strictly increasing, and its Taylor expansion at zero gives the stated small-shift expression. Dividing the mean shift $\sum_i\mu_i$ by the null standard deviation $\sigma_z\sqrt m$ of $\sum_iz_i$ gives the coherent noncentrality.
\end{proof}

\begin{remark}[Branch complementarity in the evaluated attacks]
\normalfont
Residuals of the same sign add in $C_m$. Residuals of opposite signs can cancel there while still shifting $A_m$. In the native-chunk study (Appendix~\ref{sec:exp:nativechunk}), the coherent branch detected residuals after pool deletion, whereas only the absolute-score branch detected the heterogeneous residuals after gain-$1.5$ sweep fitting. Whether either branch crosses its cutoff depends on the size of the residuals as well as their signs.
\end{remark}

\begin{remark}[Why thresholds remain empirical]
\normalfont
Two effects separate these moments from the operating thresholds. First, calibration draws each group of $m$ without replacement from a pool of $N$ development episodes. Conditional on the realized pool, the finite-population factor $(N-m)/(N-1)$ applies exactly to the variance of the underlying signed sum and to that of $A_m$, while leaving $\bbE[A_m]$ unchanged. Applying the same factor to the half-normal moments of $C_m$ additionally uses a Gaussian approximation for the signed sum. Second, the far-tail quantiles that set $(c_m^\star,a_m^\star)$ are not normal at the evaluated $m$: the sum of half-normals remains right-skewed, and a single finite pool also carries its own realization noise. With the finite-population factor, the closed forms reproduce the frozen thresholds of Appendix~\ref{sec:app:repro} to within about $3\%$ on both branches, against $14\%$ on the coherent branch without it. The verifier sets their thresholds on held-out null groups.
\end{remark}

%% file: sections/11_extended_experiments.tex
\label{sec:app:extendedexp}

\noindent This section provides the complete numerical results and secondary analyses for the four research questions in Section~\ref{sec:exp}. Cross-cutting experiments are reported once.

\subsection{RQ1: Effectiveness}
\label{sec:app:baseline-details}

Section~\ref{sec:exp:coverage} compares five ac\-tion-gen\-er\-a\-tion families and tests deterministic decoding. Tables~\ref{tab:latentcmp} and~\ref{tab:outputbaseline} give the detailed results for the one-step delay and fixed-sine comparisons, respectively. Appendix~\ref{sec:app:repro} describes both protocols. We report additional current-chunk results under RQ4.

\begin{table}[tbp]
\centering
\footnotesize
\caption{Verification with and without a one-step delay.}
\label{tab:latentcmp}
\setlength{\tabcolsep}{3.2pt}
\begin{tabular*}{\columnwidth}{@{\extracolsep{\fill}}lccc@{}}
\toprule
Method & SR (no/delay) & AUC (no/delay) & \shortstack{Delayed\\TPR$_1$} \\
\midrule
Latent watermark + MAP & $84/80\%$ & $0.9999/0.7976$ & $0.0100$ \\
\textsc{Chirp} + lag search & $82/86\%$ & $1.000/1.000$ & $1.000$ \\
Shared clean policy & $85/73\%$ & -- & -- \\
\bottomrule
\end{tabular*}
\end{table}

\begin{table}[tbp]
\centering
\footnotesize
\caption{\textsc{Chirp} and fixed-sine scores after post-processing.}
\label{tab:outputbaseline}
\setlength{\tabcolsep}{2.8pt}
\begin{tabular*}{\columnwidth}{@{\extracolsep{\fill}}lcccc@{}}
\toprule
& \multicolumn{2}{c}{AUC/TPR ($m=1$)} & \multicolumn{2}{c}{AUC/TPR ($m=16$)} \\
\cmidrule(lr){2-3}\cmidrule(lr){4-5}
Operator & \textsc{Chirp} & Sine & \textsc{Chirp} & Sine \\
\midrule
Clip $1.0$ & $1.000/1.000$ & $0.959/0.421$ &
$1.000/1.000$ & $1.000/1.000$ \\
EMA $0.5$ & $1.000/1.000$ & $0.939/0.130$ &
$1.000/1.000$ & $1.000/1.000$ \\
Jitter $0.01$ & $1.000/1.000$ & $0.961/0.415$ &
$1.000/1.000$ & $1.000/1.000$ \\
Delay $1$ & $1.000/1.000$ & $0.940/0.340$ &
$1.000/1.000$ & $1.000/1.000$ \\
\bottomrule
\end{tabular*}
\end{table}

\input{sections/11_carrier_details}

\subsection{RQ2: Fidelity and Behavioral Stealthiness}

\noindent\textbf{Sensitivity to Watermark Strength.}\label{sec:exp:eps}
We varied $\eps$ from $0$ to $2$ on LIBERO-Spatial with the $[1,4]$\,Hz band fixed (Table~\ref{tab:eps}). From $\eps=0.5$ to $1$, OpenVLA success fell from $16/20$ to $10/20$, while $\pi_0$ completed $12/20$ episodes at both strengths.

\begin{table}[tbp]\centering\footnotesize
\caption{Strength sweep on LIBERO-Spatial ($N=20$).}
\label{tab:eps}
\begin{tabular*}{\columnwidth}{@{\extracolsep{\fill}}lrrrr@{}}
\toprule
$\eps$ & OpenVLA $z$ & OpenVLA SR & $\pi_0$ $z$ & $\pi_0$ SR \\
\midrule
$0$     & $-0.7$ & $70\%$ & --- & $60\%$ \\
$0.125$ & $35.4$ & $85\%$ & $4.1$ & $75\%$ \\
$0.25$  & $43.8$ & $90\%$ & $10.0$ & $50\%$ \\
$0.5$   & $46.6$ & $80\%$ & $17.2$ & $60\%$ \\
$1.0$   & $55.4$ & $50\%$ & $35.2$ & $60\%$ \\
$2.0$   & $62.2$ & $20\%$ & $59.0$ & $50\%$ \\
\bottomrule
\end{tabular*}
\end{table}

\noindent\textbf{Paired OpenVLA Evaluation.}
We then ran OpenVLA-7B at five strengths from 100 shared initial states, ten per LIBERO-Spatial task (Table~\ref{tab:openvla-paired}a). Success fell from $89\%$ at $\eps=0.5$ to $82\%$ at $\eps=1$, matching the unmarked rate. Of the 22 pairs in which only one run succeeded, 11 favored marking and 11 favored the clean policy. We resampled pairs within tasks to obtain 95\% intervals for the change from each controller's unmarked baseline.

We also tested a controller that averaged each new command with the previous smoothed command on the six continuous channels. Smoothing reduced clean success from $82\%$ to $73\%$ and marked success at $\eps=1$ from $82\%$ to $72\%$. At all four nonzero strengths, the verifier detected every sampled group of 16 episodes, with clean-group FPRs of $0.308\%$ without smoothing and $0.133\%$ with smoothing.

\noindent\textbf{Verification after Blockwise Deletion.}
After execution, we divided the unsmoothed clean and marked logs into nonoverlapping blocks of 50 actions. We removed the $[1,4]$\,Hz bins from each block, including any shorter final block. At $\eps=1$, 32 episodes provided a median of $199.3$\,s of actions and yielded $100\%$ detection at $2.19\%$ FPR (Table~\ref{tab:openvla-paired}b).

\begin{table}[tbp]
\centering\footnotesize
\caption{OpenVLA-7B on 100 paired LIBERO-Spatial starts.}
\label{tab:openvla-paired}
\setlength{\tabcolsep}{3pt}
{\textbf{(a) Closed-loop success with and without smoothing}\par}
\begin{tabular*}{\columnwidth}{@{\extracolsep{\fill}}lrrrr@{}}
\toprule
& \multicolumn{2}{c}{No smoothing} & \multicolumn{2}{c}{Smoothing} \\
\cmidrule(lr){2-3}\cmidrule(l){4-5}
$\eps$ & SR & $\Delta$SR (pp) [95\% CI] & SR & $\Delta$SR (pp) [95\% CI] \\
\midrule
0     & 82\% & --- & 73\% & --- \\
0.5   & 89\% & $+7\ [-1,+15]$ & 76\% & $+3\ [-7,+13]$ \\
0.625 & 84\% & $+2\ [-6,+10]$ & 72\% & $-1\ [-11,+9]$ \\
0.75  & 80\% & $-2\ [-10,+6]$ & 71\% & $-2\ [-11,+8]$ \\
1     & 82\% & $0\ [-9,+8]$   & 72\% & $-1\ [-13,+11]$ \\
\bottomrule
\end{tabular*}

\smallskip
{\textbf{(b) Verification after blockwise deletion from logs}\par}
\begin{tabular*}{\columnwidth}{@{\extracolsep{\fill}}lrrrrr@{}}
\toprule
& & \multicolumn{4}{c}{TPR (\%) by marking strength $\eps$} \\
\cmidrule(l){3-6}
$m$ & FPR (\%) & 0.5 & 0.625 & 0.75 & 1 \\
\midrule
16 & 2.05 & 52.6 & 50.8 & 80.3 & 98.7 \\
32 & 2.19 & 88.5 & 88.3 & 99.3 & 100.0 \\
64 & 1.67 & $>99.99$ & $>99.99$ & 100.0 & 100.0 \\
\bottomrule
\end{tabular*}
\end{table}

\subsection{RQ3: Practicality}

These extended experiments evaluate frozen verification across task suites, deployment identification, multi-bit payloads, and endpoint and device attribution.

\noindent\textbf{Frozen Cross-Suite Verification.}\label{sec:exp:nativechunk-taskshift} We estimated one action center from 80 clean LIBERO-10 episodes and applied the same verifier to LIBERO-Spatial, Object, and Goal without using target-suite labels for calibration. Each suite contributed 100 clean and 100 marked test episodes without removal. The verifier detected all sampled groups of 16 marked episodes in each suite, with a pooled clean-group FPR of $0.0087$. Appendix~\ref{sec:app:cross-suite-deletion} reports deletion tests with matched physical starts.

\noindent\textbf{Physical-Robot Execution and Verification.}
\label{sec:exp:realrobotdetail}
The cloud endpoint added a fixed tag to the six continuous channels of a custom 3D-printed $6$-DoF arm, excluding the gripper. We used a $[1,4]$\,Hz pool, $\eps=0.25$, and a 90-step sweep at $30$\,Hz. Figure~\ref{fig:realrobot-evidence} compares the registered key with 200 alternatives. This fixed-tag test evaluates key ranking, not fresh-nonce replay resistance.

On \mbox{PiPER-X}, the hook marked six joint channels and left the gripper unchanged. We paired the clean and marked runs by initial condition. The 20 pairs include the pilot pair, in which both runs succeeded and ACT issued 400 commands per run at $10$\,Hz. The marked pilot retained a nonzero perturbation after clipping at all 400 steps. Across all pairs, clean and marked success were $19/20$ and $18/20$, a difference of one success.

\input{sections/14_deployment_checks}

\noindent\textbf{Key Ranking on a Marked Stream.}
\label{sec:exp:attrib}
We scored one marked action stream with the registered key and $2{,}000$ alternatives. The registered key scored $z=25.6$. None of the alternatives exceeded $z=5$ on this stream.

\noindent\textbf{Alignment Search.} In a separate timing experiment, the maximum wrong-key score rose from $2.36$ without alignment to $2.89$ with delay search and $3.09$ with joint delay-rate search. None exceeded $5$ in that experiment.

\begin{figure*}[t]
\centering
\includegraphics[width=2\columnwidth]{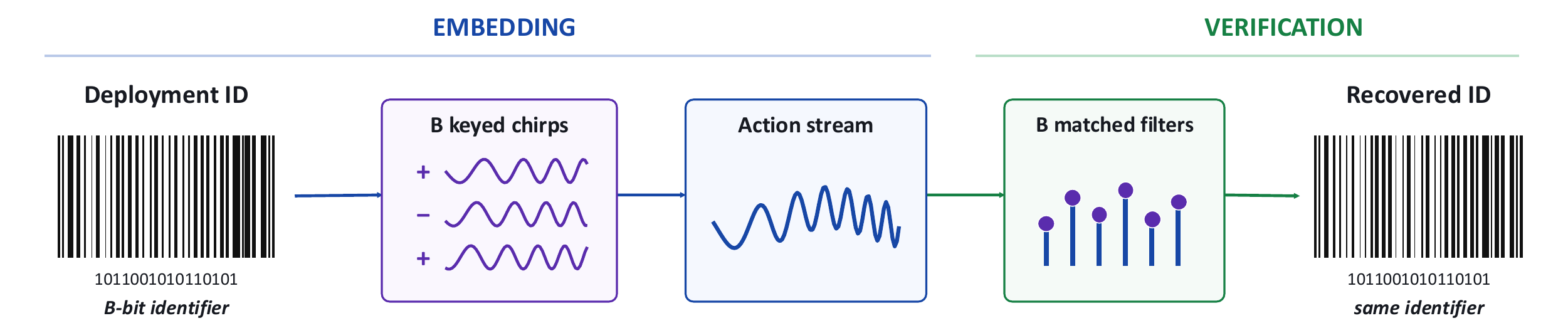}
\caption{Multi-bit attribution. A $B$-bit identifier determines the signs of
$B$ keyed chirps embedded in the action stream, and $B$ matched filters
recover the bits. The barcodes visualize the input and recovered identifiers.}
\label{fig:multibit}
\end{figure*}

\noindent\textbf{Multi-Bit Payload Evaluation.}
\label{sec:exp:multibit}
We evaluate multi-bit attribution in two settings.
Figure~\ref{fig:multibit} summarizes how a deployment identifier is encoded
and recovered.
First, we measure decoding capacity on a long action stream while keeping the
total watermark power fixed across payload sizes.
\begin{table}[tbp]
\centering
\footnotesize
\caption{Long-stream multi-bit decoding.}
\label{tab:capacity}
\setlength{\tabcolsep}{3.5pt}
\begin{tabular*}{\columnwidth}{@{\extracolsep{\fill}}lccc@{}}
\toprule
$B$ (bits) & BER (clean) $\downarrow$ & BER ($1\sigma$) $\downarrow$ &
weakest $|z|$ $\uparrow$ \\
\midrule
$1$  & $0$ & $0$ & $74.0$ \\
$8$  & $0$ & $0$ & $26.9$ \\
$16$ & $0$ & $0$ & $18.4$ \\
$32$ & $0$ & $0$ & $12.0$ \\
$64$ & $0$ & $0$ & $8.6$ \\
\bottomrule
\end{tabular*}
\end{table}
The long-stream experiment achieves zero BER through 64 bits in both noise conditions. As the fixed watermark power is divided across more bits, the weakest $|z|$ decreases from $74.0$ to $8.6$. We then evaluate 16- and 64-bit payloads in closed-loop execution under the same total watermark power. Neither payload produced a sign-decoding error in 20 episodes. Their weakest $|z|$ values are $3.7$ and $0.4$, respectively, showing that wider payloads require longer observation for confident per-bit verification. We therefore use 16 bits as the practical closed-loop payload and treat multi-bit decoding as a low-rate alternative to registry search.

\noindent\textbf{Repeated Device Tag and Two-Layer Attribution.}
\label{sec:exp:track2}
We evaluate whether a repeated device tag can identify a robot and coexist
with an episode-specific watermark. Because repetition broadens the wrong-key
score distribution, we rank the observed tag against registered device keys
rather than applying the episode-level cutoff $z^\star=5$. For both $\pi_0$
and OpenVLA, the correct device key ranks first among 501 candidates
(Table~\ref{tab:track2}).
\begin{table}[tbp]
\centering
\footnotesize
\caption{Repeated device-tag verification against 500 wrong keys.}
\label{tab:track2}
\setlength{\tabcolsep}{2.5pt}
\begin{tabular*}{\columnwidth}{@{\extracolsep{\fill}}lcccc@{}}
\toprule
Policy & Correct & Wrong std. & Wrong max & Rank \\
\midrule
$\pi_0$ & $25.3$ & $2.65$ & $17.0$ & $1/501$ \\
OpenVLA & $351.0$ & $9.52$ & $150.6$ & $1/501$ \\
\bottomrule
\end{tabular*}
\end{table}
We then place the episode and device watermarks in disjoint frequency bands.
Their respective verifiers produce scores of $41.2$ and $34.7$, while applying
either verifier to the other watermark produces scores near zero. Task success
with both watermarks was $55\%$, the same observed rate as with the device watermark alone.

\subsection{RQ4: Robustness}
\label{sec:exp:unrem}

The main text reports the primary results for candidate-pool attenuation, current-chunk removal, and causal removal. This appendix provides the complete results, additional removal attacks, fresh-challenge replay, keyless presence detection, and tests of the theoretical scaling relations.

\noindent\textbf{Candidate-Pool Analysis and Transfer.}\label{sec:exp:pooltransfer} Table~\ref{tab:mainpool} reports task utility for clean and marked executions with and without causal band-stop filtering. Here we analyze the remaining verification evidence, the role of spectral energy in frequency selection, and independent frequency selection on a different robot embodiment.
Under $[1,4]$\,Hz attenuation, the signed score reverses (AUC$_1=0.242$, TPR$_1=0.0097$, and TPR$_8=0.0002$), while the calibrated $A_8$ branch retains AUC$_1=0.765$ and TPR$_8=0.827$. Under $[5,8]$\,Hz attenuation, both branches retain AUC$_1=1.000$ and TPR$_8=1.000$. Thus, the two-sided branch retains correct-key evidence after candidate-pool attenuation.
Spectral energy narrows candidate ranges but does not establish task coupling. Across the three validation suites, $[1,4]$\,Hz contains $7.7\%$--$8.3\%$ of centered continuous-channel energy, compared with $6.1\%$ on LIBERO-10. This consistency motivates the candidate range, while the matched closed-loop interventions in Tables~\ref{tab:mainpool} and~\ref{tab:xsuite-causal} establish its task relevance.

\input{sections/11_wrist}

\noindent\emph{Independent calibration on a walker.}\label{sec:exp:locomotion} An independent fre\-quen\-cy-se\-lec\-tion run on the DreamerV3 walker also returns $[1,4]$\,Hz. Mean marked return was $460$, compared with $479$ clean, while candidate-pool attenuation reduced clean return to $83$ and marked return to $78$ (Table~\ref{tab:band}). In contrast, a watermark above the gait spectrum remains detectable but can be removed at distortion $0.27$ without reducing return. Thus, closed-loop intervention, rather than detection strength alone, identifies a band whose attenuation affects task execution.
\begin{table}[tbp]
\centering
\small
\caption{Closed-loop intervention on the DreamerV3 walker.}
\label{tab:band}
\begin{tabular*}{\columnwidth}{@{\extracolsep{\fill}}lcc@{}}
\toprule
Condition & Return $\uparrow$ & $z$ $\uparrow$ \\
\midrule
Clean & $479$ & $1.0$ \\
\textsc{Chirp}, no attack & $460$ & $17.6$ \\
\textsc{Chirp} + band-stop & $78$ & $-1.1$ \\
\textsc{Chirp} + low-pass & $64$ & $-0.2$ \\
Clean + band-stop & $83$ & $0.1$ \\
\midrule
\multicolumn{3}{@{}l}{\footnotesize Above-gait $[5,9]$\,Hz: return $470$,
$z=18.4$, removable at distortion $0.27$.} \\
\bottomrule
\end{tabular*}
\end{table}
Together with the cross-suite and cross-policy results in the main text, the walker experiment shows that task-coupled frequency selection extends beyond the primary manipulation setting and independently identifies the same $[1,4]$\,Hz range.

\noindent\textbf{Coherent Accumulation and Attenuation Cost.}\label{sec:exp:theoryalignment} We test the observation-length and attenuation relations predicted by Theorems~\ref{thm:c2}, \ref{thm:c4}, and \ref{thm:c5} and plotted in Figure~\ref{fig:theoryalignment}. We replayed the HMAC profile on the 80 held-out action streams from the fresh-challenge study and truncated every stream to the same length, so the only quantity varying across the fit is observation length. The $\sqrt K$ fit reported in Section~\ref{sec:exp:theoryalignment-main} is taken over those truncations, and the unmarked condition estimates a null center that remains stable as $K$ increases.

For attenuation, we use 12 held-out action streams containing at least 512 steps. Each clean action stream and nonce remains fixed while only the watermark amplitude is scaled by $\gamma$. For each $\gamma$, an origin-constrained fit of mean $z$ against $\sqrt K$ estimates the observation length required to reach mean $z=5$. The fitted relation is $K^\star\propto\gamma^{-1.78}$ ($R^2=0.999$), close to the predicted inverse-square scaling. The deviation from $-2$ reflects studentization using the observed action stream rather than a fixed known noise variance. These measurements support coherent $\sqrt K$ accumulation and the predicted growth in required observation length under attenuation.

\noindent\textbf{Minimum Sweep Width.}\label{sec:exp:minexcursion} We test whether a minimum sweep width improves narrow-notch robustness without increasing perturbation energy. Holding the key, nonce schedule, strength, and clean streams fixed, all three widths produced RMSE $0.0376$ and unattacked AUC$_1=1.000$. After an offline $[2,3]$\,Hz notch, AUC$_1$ increased from $0.9854$ to $0.9998$ as $\Delta_{\min}$ widened, while TPR$_8$ remained $1.000$ (Table~\ref{tab:minexcursiondetail}). The closed-loop profile therefore uses $\Delta_{\min}=1$\,Hz, improving notch robustness without changing measured distortion.

\begin{table}[tbp]
\centering
\footnotesize
\caption{Minimum sweep-width ablation.}
\label{tab:minexcursiondetail}
\setlength{\tabcolsep}{2.7pt}
\begin{tabular*}{\columnwidth}{@{\extracolsep{\fill}}lcccc@{}}
\toprule
$\Delta_{\min}$ (Hz) & RMSE & AUC$_1$ & notch AUC$_1$ & TPR$_8$ \\
\midrule
$0.5$ & $0.0376$ & $1.000$ & $0.9854$ & $1.000$ \\
$1.0$ & $0.0376$ & $1.000$ & $0.9974$ & $1.000$ \\
$1.5$ & $0.0376$ & $1.000$ & $0.9998$ & $1.000$ \\
\bottomrule
\end{tabular*}
\end{table}

\noindent\textbf{Narrowband and Offline Full-Pool Deletion.} We compare targeted narrowband attenuation with offline deletion of the candidate pool. On marked action streams, an offline $[2,3]$\,Hz band-stop retains AUC$_1=0.9988$ and TPR$_8=1.000$, while deleting the full $[1,4]$\,Hz pool reduces them to $0.5883$ and $0.0615$. These replays modify recorded streams without testing task completion, unlike Section~\ref{sec:exp:inloop}. Blind chirp fitting reduces the correct-key score from $68$ to $51$ at relative command distortion $0.19$ (Table~\ref{tab:adv}). Thus, targeted attacks retain correct-key evidence, whereas full-pool deletion substantially suppresses verification on recorded action streams.

\noindent\textbf{Current-Chunk Removal.}\label{sec:exp:nativechunk} We evaluate a strong key-blind remover that observes each complete current $\pi_{0.5}$ action chunk but no future policy output. The main text reports the primary frozen-verifier results in Table~\ref{tab:nativechunk}. Here we provide the remover construction and additional branch-specific, paired-utility, task-level, and deterministic-policy analyses.

The sweep-fitting remover fits the public chirp family with sine and cosine regressors and subtracts the maximum-energy fit from every action dimension. Pool-bin deletion retains TPR$_{16}=0.725$ at FPR$_{16}=0.0001$. At gain $1.5$, residual signs differ across episodes. The coherent branch reaches TPR$_{16}=0.544$, while the $A_{16}$ branch raises grouped TPR$_{16}$ to $1.000$. The unattacked and gain-$1.0$ conditions reach TPR$_{16}=1.000$, and all conditions have FPR$_{16}\leq0.0040$. Thus, the two-sided branch retains detection when residual signs differ.

Pool deletion changes clean success from $84\%$ to $74\%$ ($-10$ percentage
points, 95\% CI $[-24,+4]$, $p=0.302$) and marked success from $78\%$ to
$74\%$ ($-4$ points, 95\% CI $[-20,+12]$, $p=0.804$). Both sweep-fitting
conditions preserve marked success. On the same 50 clean action streams, the
causal band-stop removes $73.6\%$ of in-pool energy at distortion $0.711$,
whereas per-chunk deletion has distortion $0.260$ and leaves stream-level
in-pool energy unchanged because chunk boundaries introduce broadband
components. Their closed-loop success changes are $-60$ and $-10$ percentage
points, respectively. Thus, per-chunk deletion preserves more task utility
and retains grouped correct-key evidence.

Across leave-one-task-out replays, pool-deletion TPR ranges from $0.539$ to $0.871$ and FPR from $0$ to $0.0002$. Unattacked FPR ranges from $0.0021$ to $0.0136$, while the all-task operating point remains below 1\%. On a separate development split, pool deletion yields TPR/FPR $0.927/0.0038$ with condition-matched centers and $0.936/0.0044$ with a shared center. These results retain grouped correct-key verification across task subsets and verifier centers.

On deterministic OpenVLA-OFT, the same interface deletes the representable $2.5$\,Hz bin from each eight-action chunk. Command RMSE is $0.0830/0.0860$ on clean and marked action streams, with $20/20$ task successes in both conditions. Single-episode AUC is $0.743$. Eight-episode aggregation increases AUC to $0.969$ and gives TPR $0.689$ at 1\% FPR. Thus, aggregation retains strong correct-key separation under current-chunk deletion.

\input{sections/05_transfer}

\noindent\textbf{Verifier-Aware Causal Removal.}\label{sec:exp:adaptive} We evaluate two causal removers designed with knowledge of the public verifier but without the evaluated deployment key. The first is a residual temporal convolutional network trained to reduce differentiable episode-level and grouped verification scores while penalizing deviations from clean actions. At step $k$, it estimates and subtracts a bounded correction using only the current and previous $49$ released actions. Training uses chirps generated from independently sampled keys, and evaluation provides no future policy outputs, policy action queue, deployment key, or key-derived episode parameters. Across four held-out conditions with $50$ episodes each, grouped verification retains TPR$_{16}=0.9999$ at FPR $0.0008$, while clean and marked success fall by $20$ and $18$ percentage points. The coherent and two-sided branches independently reach TPR$_{16}=0.9999$ and $0.9962$. Leave-one-task-out TPR$_{16}$ ranges from $0.9994$ to $1.0000$, with FPR$_{16}$ from $0.0000$ to $0.0017$. Mean and p95 removal latency are $1.128$ and $1.203$\,ms, within the $20$\,Hz control period. Therefore, the learned remover does not satisfy the removal criterion: grouped verification remains near-perfect, while its utility loss exceeds the budget $\Delta_U$.

The second remover tests whether reversing the signed score can evade grouped verification. This key-blind causal ridge remover fits public chirp candidates to the released action history and subtracts the best-fitting current component. Table~\ref{tab:causalridge} reports closed-loop utility and verification at three subtraction gains.

\begin{table}[tbp]
\centering
\footnotesize
\caption{Closed-loop causal-ridge removal on $\pi_{0.5}$/LIBERO-10
($N=50$ per condition).}
\label{tab:causalridge}
\setlength{\tabcolsep}{2pt}
\begin{tabular*}{\columnwidth}{@{\extracolsep{\fill}}lccc@{}}
\toprule
Condition & \shortstack{SR, $\Delta$SR\\(pp, 95\% CI)}
& \shortstack{Signed\\$z$/TPR$_1$}
& \shortstack{Two-sided\\TPR$_8$/RMSE} \\
\midrule
No attack & $84\%$, reference & $15.22/1.000$ & $1.000/0$ \\
Ridge, $1.5$ & $88\%$, $+4\ [-8,+16]$ & $5.33/0.859$ & $1.000/0.0389$ \\
Ridge, $2.0$ & $78\%$, $-6\ [-20,+8]$ & $1.08/0.340$ & $0.990/0.0513$ \\
Ridge, $2.5$ & $84\%$, $0\ [-14,+14]$ & $-2.64/0.139$ & $0.999/0.0645$ \\
\bottomrule
\end{tabular*}
\end{table}

Utility-preserving gains weaken or reverse the signed score, but the two-sided verifier retains TPR$_8\geq0.990$. At gain $2.5$, task success remains $84\%$ while the signed score becomes negative, yet two-sided TPR$_8$ remains $0.999$. A clean-stream control at the same gain retains $84\%$ success, with no paired change ($p=1.000$) and an exceedance rate of $0.0029$. The maximum calibration and held-out FPR estimates are $0.0100$ and $0.0082$, respectively. Thus, reversing the signed score does not constitute successful removal because the two-sided branch still detects the anti-correlated correct-key evidence.

Applying the frozen verifier across $11$ ridge gains gives a minimum two-sided TPR of $0.9772$ at gain $2.10$. This sweep evaluates verification, while closed-loop utility is measured at the gains in Table~\ref{tab:causalridge}. On the OpenVLA removal frontier in Figure~\ref{fig:tiers-pareto}, the learned temporal remover requires distortion $0.24$--$0.47$, compared with $0.16$ for candidate-pool attenuation. Settings that suppress verification retain at most $4\%$ task success. Taken together, none of the evaluated verifier-aware causal attacks simultaneously causes grouped-verifier rejection and keeps task-utility loss within $\Delta_U$. Therefore, no evaluated causal attack meets the removal-success criterion.

\input{sections/11_marked_history}

\begin{figure}[tbp]
\centering
\includegraphics[width=\columnwidth]{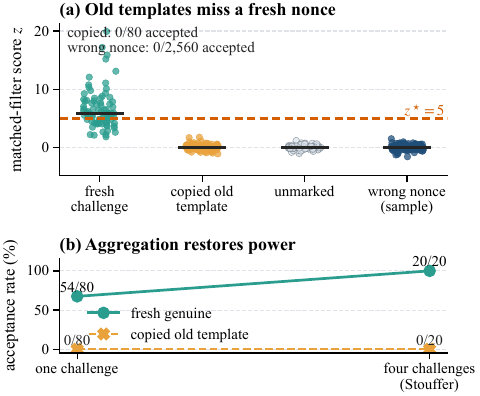}
\caption{Single- and four-episode verification of genuine and replayed
watermarks.}
\label{fig:mainfresh}
\end{figure}

\noindent\textbf{Fresh-Challenge Replay.}\label{sec:exp:freshchallenge} In the replay condition, we added the preceding episode's watermark to a clean stream and tested it against the current episode's nonce (Figure~\ref{fig:mainfresh}). For each group of four distinct challenges, Stouffer's signed score is $(z_1+z_2+z_3+z_4)/2$; we accept at a score of $5$ or above. Alongside the acceptance counts, Table~\ref{tab:freshchallenge} gives the median single-episode and minimum four-episode $z$ for genuine watermarks, and the maximum $z$ for each control.

\begin{table}[tbp]
\centering
\footnotesize
\setlength{\tabcolsep}{3pt}
\caption{Fresh-challenge replay on held-out $\pi_{0.5}$/LIBERO-10 action streams.}
\label{tab:freshchallenge}
\begin{tabular*}{\columnwidth}{@{\extracolsep{\fill}}lcc@{}}
\toprule
Input & Single episode & Four episodes \\
\midrule
Genuine watermark & $54/80\ (5.91)$ & $20/20\ (6.53)$ \\
Copied watermark & $0/80\ (1.79)$ & $0/20\ (1.50)$ \\
Unmarked & $0/80\ (1.21)$ & $0/20\ (1.22)$ \\
Wrong nonce & $0/2560\ (4.46)$ & $0/640\ (2.58)$ \\
\bottomrule
\end{tabular*}
\end{table}

None of the 80 single-episode replays was accepted, giving a one-sided 95\% binomial upper bound of $3.68\%$ on replay acceptance. Wrong-nonce comparisons share action streams and are not independent trials. When an earlier nonce was reused instead, the nonce registry accepted all 80 first uses and rejected all 80 reuses before verification.

\noindent\textbf{Keyless Presence Detection and Partial Marking.}\label{sec:exp:keylessdetail} We first test whether an adversary without the deployment key can detect watermark presence from timestamped actions at $20$\,Hz while knowing the public \textsc{Chirp} configuration. The band-power and blind generalized likelihood-ratio test (GLRT) detectors require known-clean streams for calibration, while the learned detectors additionally require $80$ labeled clean/marked pairs. These reference data are difficult to obtain because the adversary does not initially know which executions are marked. At $K=128$, the detectors achieve TPR $0.72$--$1.00$ at $5\%$ FPR (Table~\ref{tab:keyless}).

\begin{table}[tbp]
\centering
\footnotesize
\caption{Keyless watermark detection by observation length.}
\label{tab:keyless}
\setlength{\tabcolsep}{3.2pt}
\begin{tabular*}{\columnwidth}{@{\extracolsep{\fill}}lcccc@{}}
\toprule
Detector & \multicolumn{3}{c}{AUC} & TPR at $5\%$ FPR \\
\cmidrule(lr){2-4}
& $K{=}32$ & $K{=}64$ & $K{=}128$ & $K{=}128$ \\
\midrule
Band power       & $0.911$ & $0.958$ & $0.947$ & $0.72$ \\
Blind chirp GLRT & $0.515$ & $0.828$ & $0.918$ & $0.72$ \\
Feature logistic & $0.981$ & $0.997$ & $0.998$ & $0.99$ \\
Feature forest   & $0.980$ & $0.994$ & $0.997$ & $1.00$ \\
\bottomrule
\end{tabular*}
\end{table}

\begin{figure}[tbp]
  \centering
  \includegraphics[width=\columnwidth]{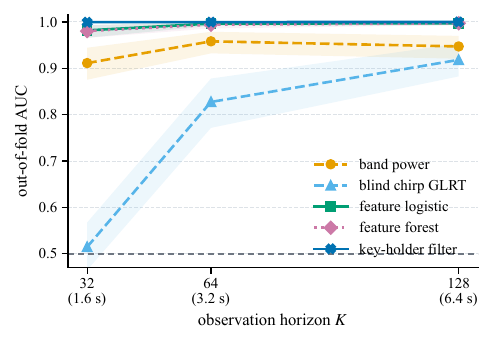}
  \caption{Keyless-presence AUC by observation horizon.}
  \label{fig:app:keyless}
\end{figure}

Figure~\ref{fig:app:keyless} shows how detection changes with observation length. At $K=128$ (6.4\,s), the paired-bootstrap 95\% confidence intervals are $[0.921,0.970]$, $[0.883,0.953]$, $[0.994,1.000]$, and $[0.993,1.000]$ for the four detectors in Table~\ref{tab:keyless}. Their leave-one-task-out AUCs are $0.947$, $0.918$, $0.994$, and $0.995$, respectively. Under these reference-data assumptions, the detectors can identify watermark presence across observation horizons and held-out tasks, but they neither recover the deployment key nor identify the source deployment. By comparison, correct-key verification reaches AUC $1.000$.

However, \textsc{Chirp} can reduce keyless detectability by marking only a key-derived fraction of action chunks. At a marked fraction of $0.125$, GLRT AUC decreases from $0.908$ to $0.527$, while forest AUC decreases from $0.998$ to $0.623$ (Table~\ref{tab:partial}). Grouped correct-key verification retains TPR$_{16}=1.000$, and single-episode TPR remains $0.815$.

\begin{table}[tbp]
\centering
\footnotesize
\caption{Keyless detection, correct-key verification, and task utility under
partial marking ($N=100$ per condition).}
\label{tab:partial}
\setlength{\tabcolsep}{3.0pt}
\begin{tabular*}{\columnwidth}{@{\extracolsep{\fill}}lcccccc@{}}
\toprule
& \multicolumn{3}{c}{Keyless AUC} &
\multicolumn{2}{c}{Owner TPR} & \\
\cmidrule(lr){2-4}\cmidrule(lr){5-6}
Marked fraction & Band & GLRT & Forest & $m{=}1$ & $m{=}16$ & SR \\
\midrule
$1.000$ & $0.954$ & $0.908$ & $0.998$ & $1.000$ & $1.000$ & $0.91$ \\
$0.500$ & $0.806$ & $0.665$ & $0.909$ & $0.960$ & $1.000$ & $0.86$ \\
$0.250$ & $0.693$ & $0.572$ & $0.779$ & $0.940$ & $1.000$ & $0.92$ \\
$0.125$ & $0.579$ & $0.527$ & $0.623$ & $0.815$ & $1.000$ & $0.88$ \\
\bottomrule
\end{tabular*}
\end{table}

Across marked fractions, task success remains $0.86$--$0.92$ and does not differ significantly from the $0.93$ unmarked condition (all $p\geq0.092$).

\noindent\textbf{Additional Public-Knowledge Attacks.}\label{sec:exp:adv} The main text reports causal and current-chunk removal. Table~\ref{tab:adv} summarizes additional attacks that know the public construction and candidate pool but not the deployment key $\kappa$. The wrong-key row counts individual queries.

\begin{table}[tbp]
\centering
\footnotesize
\caption{Key-blind attacks using the public \textsc{Chirp} design.}
\label{tab:adv}
\begin{tabular}{@{}
>{\raggedright\arraybackslash}p{0.27\columnwidth}
>{\raggedright\arraybackslash}p{0.67\columnwidth}
@{}}
\toprule
Attack & Key result \\
\midrule
Wrong-key attribution
& 3000 wrong keys, $0$ crossings, $\max |z|=1.88$ \\
Carrier-shape notch
& $[2,3]$\,Hz notch: cosine $75\!\to\!1.5$, noise
$255\!\to\!-1.9$, sweep $68\!\to\!37.5$ \\
Offline deletion
& narrow/full-pool deletion AUC$_1$/TPR$_8$: $0.9988/1.000$ and
$0.5883/0.0615$, with task utility not evaluated offline \\
Time-varying notch
& Short-time Fourier transform (STFT) peak tracking: sweep $z\geq8.47$,
tone $z=4.56$ \\
Estimate--subtract
& Blind fit: $z:68\!\to\!51$, distortion $0.19$ \\
Timing and resampling
& Relay, warp, and resample${+}$notch: searched $z=6.8$--$34$,
wrong-key $<2$ \\
Rollout averaging
& $N=32$: nonce-specific episode $z:76\!\to\!3$, repeated device tag $z=76$ \\
\bottomrule
\end{tabular}
\end{table}

No wrong key crossed the threshold in the query test in Table~\ref{tab:adv}. Narrow notches, blind fitting, and timing transformations retain \textsc{Chirp}'s correct-key evidence. Complete pool deletion suppresses episode-level verification in the offline setting, where task utility is not evaluated. Rollout averaging cancels nonce-specific episode watermarks while leaving the repeated device tag detectable, consistent with the two attribution modes. The closed-loop experiments above evaluate whether removal preserves task utility.

%% file: sections/11_carrier_details.tex
\paragraph{CoNoCo comparison and band calibration.}\label{sec:app:conoco-details}
On CoNoCo's native stochastic navigation policy, independent calibration and test cohorts of 100 episodes each give AUC and TPR of 1 with 0/100 clean positives. Mean reward changes from 0.722 to 0.541 (paired difference $-0.180$, 95\% CI $[-0.344,-0.015]$).

On the public Walker Walk checkpoint, attenuating the equal-width high-frequency control for an alternative candidate band reduced return by 12.6--12.9\%, exceeding the 10\% admission limit at both strengths. In a separate CoNoCo band-attenuation test, native- and shared-band TPR$_{16}$ were 0.985 and 0.992 without filtering. Both fell to zero after candidate-band attenuation, while clean mean return fell from 965.31 to 62.46.

Both tests in Table~\ref{tab:conoco} use overlapping groups of 16 episodes. On Walker Walk, mean verification time per unfiltered stream was about 0.12\,ms for \textsc{Chirp} and 184--185\,ms for CoNoCo with its released rate search.

\paragraph{Carrier Choice under Timing Distortion.}\label{sec:app:carrier-timing}
For each carrier in Table~\ref{tab:conoco}b, the verifier compared the claimed template with 32 decoys without searching over lags. Each carrier's thresholds came from the same 100 clean development episodes. We varied the maximum displacement of a sinusoidal time warp over 0, 1, 2, 3, 4, 6, and 8 steps ($0.4$\,s at eight steps), keeping the recording length and timestamp grid fixed.

All five carriers retained TPR$_{16}=1$ through three steps. Each rate uses the 4,845 overlapping subsets of 16 out of 20 recordings.

%% file: sections/14_deployment_checks.tex
\phantomsection\label{sec:app:projection}\noindent\textbf{Verification after Safety Projection.}
We clipped the six continuous action channels at the three limits in Table~\ref{tab:projection-check}. At each limit, the verifier scored the clipped commands from 100 clean and 100 marked test runs, separate from the 100 clean development runs.

\begin{table}[ht]
\centering\small
\caption{Task success and watermark retention after clipping.}
\label{tab:projection-check}
\setlength{\tabcolsep}{4pt}
\begin{tabular*}{\columnwidth}{@{\extracolsep{\fill}}lccc@{}}
\toprule
Clip limit & \shortstack{Clean/marked\\SR (\%)} & \shortstack{Watermark energy\\retained (\%)} & FPR$_{16}$ (\%) \\
\midrule
$\pm1.00$ (native) & 80/80 & 99.81 & 0.002 \\
$\pm0.75$ & 83/81 & 97.59 & 0.361 \\
$\pm0.50$ & 45/49 & 91.29 & 0.013 \\
\bottomrule
\end{tabular*}
\end{table}

\phantomsection\label{sec:app:video-distortion}\noindent\textbf{Video Distortion and Blind Stabilization.}
We recorded 100 clean and 100 marked simulation videos ($256\times256$, 20\,Hz), reserving 10 of each for development, 40 for calibration, and 50 for testing. We applied each distortion to the same test recordings. With the stationary-camera threshold, JPEG compression at qualities 50 and 20 preserved the single-episode TPR of 0.48.

A fixed gray square covering the central $10\%$ or $25\%$ of each frame yielded single-episode AUCs of 0.930 and 0.951, respectively, compared with 0.967 without occlusion. At the same threshold, TPR was 0.40 and 0.34, with no false matches on 50 clean videos for either mask.

One- and three-pixel camera jitter both reduced TPR to zero. Estimating camera translation from background features in the observed frames restored TPR to 0.44 and 0.24, with no false matches on the 50 clean videos.

To test one claimed key across episodes, we summed the motion scores using each episode's nonce. For each camera condition and group size we set the threshold to the larger of two 95th percentiles: scores on 40 clean calibration videos and wrong-key scores on 40 marked calibration videos. Table~\ref{tab:video-group-check} reports the eight-episode results (median 42.1\,s of footage).

\begin{table}[ht]
\centering\small
\caption{Claimed-key verification from eight video episodes.}
\label{tab:video-group-check}
\setlength{\tabcolsep}{4pt}
\begin{tabular*}{\columnwidth}{@{\extracolsep{\fill}}lrrr@{}}
\toprule
Camera condition & Owner TPR & Clean FPR & \shortstack{FPR per wrong key\\(marked videos)} \\
\midrule
Stationary & 1.0000 & 0.0000 & 0.0523 \\
1-pixel jitter & 0.9990 & 0.0000 & 0.0591 \\
3-pixel jitter & 0.9694 & 0.0000 & 0.0521 \\
\bottomrule
\end{tabular*}
\end{table}

\noindent\textbf{Searching a Video Registry.}
We retrospectively tested one registered key and 32 alternatives on the same videos. For each camera condition and group size, we calibrated a cutoff on the maximum over 33 keys for unmarked groups and the maximum over 32 wrong keys for marked groups. We took the larger of the two empirical 95th percentiles. The 40 clean and 40 marked calibration recordings were separate from the test recordings. We used different wrong keys for calibration and testing, holding each key fixed across a group's episode nonces.

\begin{table}[tbp]
\centering\footnotesize
\caption{Search over 33 keys using eight video episodes.}
\label{tab:registry-video}
\begin{tabular*}{\columnwidth}{@{\extracolsep{\fill}}lrrrr@{}}
\toprule
&\multicolumn{3}{c}{Marked groups}& Clean groups\\
\cmidrule(lr){2-4}\cmidrule(l){5-5}
Camera & Correct & Mis-ID & Any wrong & Any match\\
\midrule
Stationary & 0.9926 & 0.0000 & 0.0986 & 0.0004\\
1-pixel jitter & 0.9902 & 0.0000 & 0.1404 & 0.0042\\
3-pixel jitter & 0.8558 & 0.0006 & 0.1584 & 0.0356\\
\bottomrule
\end{tabular*}
\end{table}

Table~\ref{tab:registry-video} counts a correct identification or a misidentification only when the winning key passes. A wrong key can also pass without winning. With three-pixel jitter, a wrong key won and passed in $0.06\%$ of marked groups, but at least one wrong key passed in $15.84\%$. At four episodes, $10.24\%$ of clean groups passed under the same jitter. The 5\% target therefore did not hold uniformly.

Each rate for $m>1$ uses 5,000 overlapping groups drawn from 50 test videos per class. With three-pixel jitter at $m=8$, task-stratified source bootstrap intervals (95\%) were $[0.610,0.953]$ for correct identification and $[0,0.185]$ for a clean match.

%% file: sections/11_wrist.tex
\phantomsection\label{sec:app:wrist}\noindent\textbf{Band Reuse under Changes in Mass.}
We reused the $[1,4]$\,Hz band in two $\pi_{0.5}$/LIBERO-10 simulations, each with its own baseline. We first added wrist loads and updated the controller's dynamics model. Separately, we scaled the mass and inertia of movable objects at fixed geometry. Each setting used 100 clean development runs and 100 matched test starts per marking and filtering condition.

\begin{table}[ht]
\centering\footnotesize
\caption{Band reuse across wrist loads and object masses.}
\label{tab:wrist-check}
\setlength{\tabcolsep}{3pt}
\begin{tabular*}{\columnwidth}{@{\extracolsep{\fill}}lcccr@{}}
\toprule
& \multicolumn{3}{c}{Clean/marked success (\%) by filter} & Unfiltered \\
\cmidrule(lr){2-4}
Setting & None & $[1,4]$\,Hz & $[5,8]$\,Hz & FPR$_{16}$ (\%) \\
\midrule
Wrist $+0.00$\,kg & 81/85 & 25/27 & 84/78 & 0.248 \\
Wrist $+0.25$\,kg & 84/82 & 29/25 & 79/79 & 0.279 \\
Wrist $+0.50$\,kg & 85/83 & 26/23 & 81/84 & 0.077 \\
\midrule
Object $1\times$ & 75/78 & 23/30 & 76/75 & 0.072 \\
Object $2\times$ & 74/81 & 22/23 & 76/82 & 0.054 \\
Object $4\times$ & 74/77 & 20/19 & 69/82 & 0.001 \\
\bottomrule
\end{tabular*}
\end{table}

Attenuating the selected band reduced success by 55--60 percentage points across wrist loads and 48--58 points across object masses (Table~\ref{tab:wrist-check}). Control-band attenuation changed success by at most 7 points. On unfiltered commands, the original task-centered verifier retained TPR$_{16}=1$ in all six settings without recalibration.

%% file: sections/05_transfer.tex
\phantomsection\label{sec:app:cross-suite-deletion}\noindent\textbf{Cross-Suite Verification after Chunk Deletion.}
We tested $\pi_{0.5}$ on all 30 tasks in LIBERO-Spatial, Object, and Goal. At each strength, we ran 100 episodes per suite and condition (clean or marked, with or without deletion), starting from the same task layout and physical state across conditions. At the default strength ($\eps=0.5$), deleting the candidate-band bins in each action chunk left marked success nearly unchanged: $90.3\%$ without deletion and $90.7\%$ with it (paired loss $-0.3$ percentage points, 95\% CI $[-3.0,+2.7]$). On these matched runs, the fixed 16-episode verifier detected $100\%$ of marked groups without deletion and $9.1\%$ after deletion. The respective clean-group FPRs were $0.079\%$ and $0.144\%$.

\begin{table}[tbp]
\centering\footnotesize
\caption{Current-chunk deletion across three LIBERO suites.}
\label{tab:paired-removal}
{\textbf{(a) Marked task success}\par}
\begin{tabular*}{\columnwidth}{@{\extracolsep{\fill}}lrrc@{}}
\toprule
$\eps$ & No deletion & Deletion & Paired loss (pp) [95\% CI] \\
\midrule
0.75 & 91.3\% & 90.7\% & $+0.7\ [-2.7,+4.3]$ \\
1.00 & 91.7\% & 89.3\% & $+2.3\ [-1.7,+7.0]$ \\
\bottomrule
\end{tabular*}

{\textbf{(b) Verification after deletion}\par}
\begin{tabular*}{\columnwidth}{@{\extracolsep{\fill}}lrr rrr@{}}
\toprule
Cutoffs & $\eps$ & $m$ & TPR (\%) & FPR (\%) & \shortstack{Median group\\time (s)} \\
\midrule
Transfer & 0.75 & 16 & 38.5 & 0.167 & 105.5 \\
Transfer & 1.00 & 16 & 72.7 & 0.164 & 108.3 \\
\midrule
$m$-specific & 1.00 & 16 & 54.8 & 0.016 & 108.3 \\
$m$-specific & 1.00 & 32 & 95.2 & 0.017 & 217.4 \\
$m$-specific & 1.00 & 64 & $>99.99$ & 0.024 & 435.5 \\
\bottomrule
\end{tabular*}
\end{table}

At $\eps=1$, 274 of 300 unmarked runs and 275 of 300 marked runs succeeded without deletion (paired change $+0.3$ percentage points, 95\% CI $[-2.7,+3.3]$). Deletion cost $2.3$ points of marked success (Table~\ref{tab:paired-removal}a).

To isolate the effect of observation length, we held the strength and executions fixed and calibrated the thresholds separately for each group size using independent development episodes. At $\eps=1$, increasing the group from 16 to 32 episodes raised detection from $54.8\%$ to $95.2\%$ after deletion (Table~\ref{tab:paired-removal}b). Of 16, 32, and 64 episodes, 32 was the smallest tested budget to reach 95\% detection at or below 1\% clean-group FPR. Those 32 episodes contained a median of $217.4$ seconds of actions. At the default strength, even 64 episodes gave only $51.2\%$ detection.

%% file: sections/11_marked_history.tex
\phantomsection\label{sec:app:history-causal}\noindent\textbf{Causal Removal Learned from Marked Histories.}
We trained removers on 10, 40, or 80 marked episodes with no clean references or deployment key. They saw only current and past commands at run time. We tested the learned three-dimensional subspace and its complement at three gains. Including random-subspace, full-space, and unattacked controls gave 25 settings, each with 40 clean and 40 marked test executions.

Across all 18 settings for the history-trained removers, the verifier detected $100\%$ of the sampled groups of 16 marked episodes. The clean-group false-positive rate was below $1\%$ in 17 settings and $7.7\%$ in one.

%% file: sections/10_repro_appendix.tex
\label{sec:app:repro}

We provide detailed configurations here. Unless stated otherwise, manipulation experiments run at $20$\,Hz with $\eps=0.5$, $B_{\mathrm{pool}}=[1,4]$\,Hz, sweep period $P=128$, and minimum sweep width $\Delta_{\min}=1$\,Hz. The gripper is excluded. The cross-family tests (Table~\ref{tab:mainbreadth}) and the delay comparison (Table~\ref{tab:latentcmp}) used a SHA-256 template generator without a minimum sweep width. The fresh-challenge analysis applies to the HMAC-based construction in \eqref{eq:kdf}.

\noindent\textbf{Access Models.} Table~\ref{tab:accessmodels} summarizes the information available at each attack or audit interface. The watermark construction, candidate pool, detector, and episode nonce are public, while the deployment key and watermark remain secret.

\begin{table}[tbp]
\centering
\footnotesize
\caption{Access models used in the evaluation.}
\label{tab:accessmodels}
\setlength{\tabcolsep}{3pt}
\begin{tabular}{@{}
>{\raggedright\arraybackslash}p{0.25\columnwidth}
>{\raggedright\arraybackslash}p{0.69\columnwidth}
@{}}
\toprule
Interface & Available and excluded information \\
\midrule
Causal attacker & Observes the current and previously released actions, but not future policy outputs, queued actions, the deployment key, or key-derived episode parameters. \\
Current-chunk attacker & Observes previously released actions and the complete chunk decoded for the current query, but not outputs from future policy queries, the deployment key, or the key-derived watermark. \\
Keyless observer & Receives time-stamped numerical actions and public parameters, but not the deployment key or key-derived episode parameters. \\
Action-stream auditor & Receives issued or executed actions and verifies them using the episode nonce and registered deployment key or a key-holding service. \\
Observation-only auditor & Receives end-effector motion or fixed-view video and verifies it using the episode nonce and registered deployment key or a key-holding service, without access to numerical actions. \\
\bottomrule
\end{tabular}
\end{table}

\noindent\textbf{Cross-Family and Baseline Experiments.} Cross-family verification uses $50/50/50/10/30$ episodes for OpenVLA-7B, $\pi_0$, ACT, DreamerV3, and RynnVLA-002. ACT runs at $50$\,Hz, while the remaining manipulation policies run at $20$\,Hz. The same-checkpoint comparison uses $100$ LIBERO-10 initializations, $50$-action chunks, and a $520$-step episode cap. The fixed-sine baseline uses a $1$--$2$\,Hz carrier with amplitude $0.02$. Latent MAP verification uses $10$ solver steps, $100$ Adam iterations, learning rate $0.1$, and four random starts.

\noindent\textbf{Filtering and Current-Chunk Removal.} Candidate-pool intervention uses $100$ episodes per condition and a fourth-order causal band-stop filter over either the $[1,4]$\,Hz candidate pool or the $[5,8]$\,Hz control band. Utility intervals use $50{,}000$ paired bootstrap samples and exact McNemar tests. Current-chunk removal uses $50$ clean and $50$ marked episodes per condition, $50$-action chunks, and episode groups of size $m=16$. Chirp fitting searches a $13\times13$ endpoint grid with ridge $0.1$ and subtraction gains $1.0$ and $1.5$. Detector operating points use $100{,}000$ grouped samples.

\noindent\textbf{Cross-Suite Verification.} The frozen verifier is calibrated on $80$ earlier clean LIBERO-10 episodes and evaluated without retuning on $100$ episodes per condition in each of LIBERO-Spatial, Object, and Goal. Verification uses groups of $16$ episodes, $100{,}000$ grouped samples, and $500$ task-cluster bootstrap samples.

\input{sections/10_grouped_protocol}

\noindent\textbf{Replay and Keyless Presence.} Fresh-challenge replay uses $20$ calibration and $80$ evaluation episodes, $32$ wrong nonces per episode, and aggregation sizes $m\in\{2,4,8\}$. Keyless presence detection uses $100$ clean and $100$ marked action streams at horizons $K\in\{32,64,128\}$. The blind GLRT searches the public $13\times13$ endpoint grid, while learned detectors use $80$ labeled clean/marked pairs. Evaluation uses paired five-fold and leave-one-task-out splits with $2{,}000$ bootstrap samples.

\noindent\textbf{Causal Removal.} The learned remover is a residual temporal convolutional network with width $64$, dilations $1,2,4,8$, and a history of $50$ released actions. It is trained for $4{,}000$ steps on $1{,}895$ windows from $80$ host episodes and validated on $453$ windows from $20$ disjoint episodes. Evaluation uses $50$ episodes per held-out condition and $100{,}000$ groups of $16$ episodes. The causal ridge remover uses forgetting factor $0.99$, ridge $8$, a $32$-step warm-up, estimate cap $0.5$, and gains $1.5$, $2.0$, and $2.5$; its null thresholds use $50{,}000$ resamples.

\noindent\textbf{Lossy Observation.} We use $30$ marked episodes and test noise levels $0.5/1/2\,\sigma$, phase jitter of $0.5/1/2$ control steps, delays of $1/2/3$ steps, and frame-drop probabilities $0.1/0.25/0.5$. Motion and video thresholds are calibrated separately on held-out null traces from the corresponding observation channel. The physical camera remains fixed and the robot remains visible throughout video capture.

Episodes are the independent experimental units; grouped resamples estimate detector operating points and are not treated as independent trials. Detector thresholds, watermark parameters, and aggregation sizes are fixed before held-out evaluation.

%% file: sections/10_grouped_protocol.tex
\paragraph{Grouped verification.}
The task-centered verifier estimates a separate mean action for each task. The transfer verifier uses one center estimated on LIBERO-10, so it needs no task labels from a new suite. Both compare the expected template with 32 fixed decoys without searching over time lags. Table~\ref{tab:paired-removal} also reports the transfer scores with thresholds set separately for each group size by resampling independent development episodes with replacement.

For OpenVLA-7B (Table~\ref{tab:openvla-paired}), we calibrated the task-centered verifier on 100 separate, unsmoothed clean episodes. For each $m$, we drew $500{,}000$ development groups with replacement and fixed the cutoffs across strengths, smoothing, and log edits. We estimated TPR and FPR from $100{,}000$ groups of $m$ distinct test episodes per condition, applying the same transformation to clean and marked commands.

The cross-family study pairs executions by episode identifier. In the cross-suite deletion study (Table~\ref{tab:paired-removal}), conditions shared the task layout and physical state after the simulator settled. Rendered images could differ. For paired task-success intervals we resampled tasks within each suite (300 episodes per pooled condition). Each verification group contained distinct episodes, but an episode could recur in different groups. Observation time is the total number of recorded steps in the group divided by the control rate.

%% file: sections/13_extended_method.tex
\subsection{Device-Level Watermark}
\label{sec:track2}

\begin{definition}[Repeated device tag]\label{def:track2}
A \emph{repeated device tag} fixes the episode identifier to a constant $e_0$
in firmware and uses a per-device key $\kappa_{\mathrm{dev}}$, so the injected
signal $s^{\kappa_{\mathrm{dev}}}_k$ is the same template on every episode and
under any policy that runs on the device.
\end{definition}

Below-policy embedding covers open-weight and edge settings. A fixed template
persists across policy changes but is easier to estimate or copy. Replay-aware
firmware instead tests $F_{\kappa_{\mathrm{dev}}}(e)$ on a fresh nonce and
rejects reuse. Our device study evaluates both the repeated profile and HMAC
challenges (the copied-template replay study,
Appendix~\ref{sec:exp:freshchallenge}).

Suppose an attacker averages $N$ captured copies of the same deterministic
trajectory, $\bar a=N^{-1}\sum_i\tilde a^{(i)}$. With fresh episode nonces,
the templates are pseudorandom draws under the long-term key, and the
matched-filter contribution for any one nonce vanishes as $N$ grows. With a
repeated device tag, all
$s^{\kappa_{\mathrm{dev}}}$ are identical, so averaging retains the mark.
Repetition therefore trades cancellation resistance for easier template
estimation. Fresh challenges provide replay-aware specificity when needed.
The corresponding averaging experiment appears in
Table~\ref{tab:adv}.

A fixed key changes the effective calibration unit. We form one mean
projection $T_e$ per episode and test
$Z_{\mathrm{dev}}=\bar T\sqrt{E}/\hat s_T$ against a bank of wrong keys, where
$E$ is the number of episodes, $\bar T$ their mean projection, and $\hat s_T$
its sample standard deviation.
We use this statistic to rank candidate device keys. The resulting rank is conditional on the device being represented in the registry.

\subsection{Two-Layer Coexistence}
\label{sec:twolayer}

Frequency separation allows endpoint and device tags to share one stream. The
owner injects $s_k=s^{\mathrm{dev}}_k+s^{\mathrm{ep}}_k$ with disjoint bands
$B_{\mathrm{dev}}\cap B_{\mathrm{ep}}=\emptyset$, each with its own key. For
vectorized templates $v_{\mathrm{dev}}$ and $v_{\mathrm{ep}}$, we measure
\[
 \mu_{\mathrm{cross}}=
 \frac{|\langle v_{\mathrm{dev}},v_{\mathrm{ep}}\rangle|}
 {\lVert v_{\mathrm{dev}}\rVert\lVert v_{\mathrm{ep}}\rVert}
\]
over the issued window. Frequency separation usually lowers this coherence,
but the issued pair is checked before use.

\subsection{Multi-Bit Payload for Attribution}
\label{sec:payload}

\textsc{Chirp} can carry a $B$-bit deployment identifier
$\mathsf{id}\in\{0,1\}^B$. The owner derives independent keyed tuples and multiplexes
signed carriers,
\begin{equation}
  s^{\kappa,\mathsf{id}}_k
  =\frac{\eps}{\sqrt B}\sum_{b=1}^{B}(-1)^{\mathsf{id}_b}
  \cos\!\phi_k^{(b)}\,(d^{(b)}\!\odot M)\odot\sigma .
  \label{eq:multibit}
\end{equation}
Here $\phi_k^{(b)}$ is the phase of chirp $b$ at control step $k$. The $1/\sqrt B$ split preserves the nominal power budget.
The decoder runs $B$ matched filters and reads each bit from the sign of its
statistic.

Random frequencies and directions do not guarantee orthogonal finite chirps.
For unit-norm templates $v_b$, let
$\mu_B=\max_{b\ne b'}|\langle v_b,v_{b'}\rangle|$. The issuer rejects
high-coherence codebooks and calibrates the full decoder, including its
multiple-testing rule, on held-out streams.

Under an ideal orthogonal-codebook, equal-variance approximation, splitting
fixed power over $B$ carriers reduces each expected score from $z_1$ to
$z_1/\sqrt B$. If $z_B^\star$ is a family-wise calibrated threshold, the
planning rule is
\begin{equation}
  B \lesssim \left(\frac{z_1}{z_B^\star}\right)^2 .
  \label{eq:capacity}
\end{equation}
Finite-template coherence, unequal variances, and error correction determine
usable payload. The supporting long-stream and in-loop measurements are
reported in Appendix~\ref{sec:app:extended-evaluation}.

Payload decoding costs $O(B)$ filters. Registry scanning carries no payload.